# Quantum Computing-Based Discovery of Crystalline Network Topologies

Shinyoung Kang, Jihan Kim*

Department of Chemical and Biomolecular Engineering, Korea Advanced Institute of Science and Technology 291 Daehak-ro, Yuseong-gu Daejeon 34141, Republic of Korea

* E-mail: jihankim@kaist.ac.kr. Phone: +82-42-350-7311 (Corresponding author)

## Abstract

Here, we introduce Quantum Computing-based Crystalline Topology Design (QCTD), a hybrid quantum-classical framework that formulates topology discovery as a combinatorial optimization problem over symmetry-constrained graph connectivity. QCTD assigns one qubit to each orbit of symmetry-equivalent edges and encodes constraints on node coordination, edge-translation rank and connectivity in a Hamiltonian. Classical optimization of node positions and unit-cell parameters then yields crystallographic embeddings. Using variational quantum algorithms, we validated the framework through noiseless simulations and IBM quantum hardware calculations. For the known hcb, bcu, kgd, and sdb nets, QCTD successfully recovered the target connectivities as the ground-state solutions. Furthermore, QCTD identified two novel crystalline topologies, qctd-1 and qctd-2, under rationally selected design conditions. Both are three-dimensional binodal nets with orthorhombic symmetry and coordination-number combinations of (7, 8) and (6, 7), respectively. These results highlight the potential of QCTD for the rational design of crystalline topologies without predefined parent nets.

## Introduction

Crystalline topology is one of the central design variables in network-forming crystalline materials such as metal-organic frameworks (MOFs) and covalent organic frameworks (COFs). By abstracting a crystal structure into vertices and edges, periodic-net representations describe how molecular or inorganic building units are connected throughout space. This connectivity determines the global framework architecture and strongly influences pore dimensionality[1], accessible pore space[2], framework density[3], and other structure-dependent properties[4-6]. The language of periodic nets has therefore become central to reticular chemistry, while resources such as the Reticular Chemistry Structure Resource (RCSR)[7] and Euclidean Patterns In Non-Euclidean Tilings (EPINET)[8] databases have provided a systematic framework for classifying crystalline structures and guiding the design of novel topologies.

The discovery and classification of crystalline topologies using conventional computational methods have generally followed two routes: (1) experiment-guided derivation and (2) mathematical enumeration. In experimental derivation, an experimentally determined crystal structure is reduced to its underlying net after synthesis by identifying its building units and connectivity. The resulting net serves as a parent structure from which additional topology candidates are systematically derived through graph transformations. In the RCSR nomenclature, for example, the dia net can be transformed through vertex augmentation into dia-a, converted into a binary net such as dia-b, or combined into an interpenetrated structure such as dia-c[7]. Thus, experimentally identified nets are not merely classified after synthesis but can also provide structural templates for generating families of related hypothetical topologies. However, this approach has a limitation in that it requires an experimentally synthesized structure as its starting point and therefore cannot directly predict a completely unexpected parent topology before synthesis.

In mathematical enumeration, by contrast, candidate nets are generated according to predefined crystallographic, geometric, or graph-theoretical rules. For example, many nets in the RCSR database can be represented by homogeneous sphere packings, in which all spheres are related by symmetry and the centers of touching spheres are connected by edges[7]. Such sphere packings have been systematically studied in the cubic[9], tetragonal[10], orthorhombic[11] and triclinic[12] crystal systems. Similarly, the EPINET project generated three-periodic Euclidean nets by enumerating hyperbolic tilings and projecting them onto the P, D, and G triply periodic minimal surfaces[8]. Mathematical enumeration can generate hypothetical topologies without prior experimental information, but the accessible search space is determined by the assumptions used to define the enumeration, such as the selected crystal symmetry, lattice parameters, edge lengths, and other geometric rules. Consequently, the method can systematically explore a restricted topology family, but it becomes increasingly difficult to extend the same strategy to a much broader and less constrained topology space.

This limitation becomes particularly important for low-symmetry crystal systems. Orthorhombic, monoclinic, and triclinic systems possess greater geometric freedom than cubic or tetragonal systems (Table S1) and, in principle, should allow a wider variety of periodic arrangements and connectivity patterns. However, of the 2,535 RCSR topologies analyzed in this study, only 514 (20.3%) belong to low-symmetry crystal systems, whereas the remaining 79.7% belong to higher-symmetry systems (Figure 1a). The same tendency becomes even more pronounced as topological complexity increases, here measured by the number of nodes in the unit cell. High-symmetry topologies dominate the distribution in the 21-50 node range and extend to far more complex cases, reaching as many as 1,632 nodes per unit cell in the cubic mtn-e-a topology (Figure S1a). By contrast, low-symmetry topologies are concentrated mainly in the 6-10 node range, and the largest reported example reaches only 124 nodes, corresponding to the orthorhombic tim-a topology (Figure S1b).

Importantly, this discrepancy does not necessarily indicate that discovering low-symmetry topologies is intrinsically more challenging than discovering high-symmetry ones, because experimentally synthesized frameworks continue to reveal previously unreported nets in low-symmetry crystal systems. ROD-6, for example, crystallizes in the orthorhombic space group $Cccm$, and deconstruction of its rod-based framework revealed the previously unreported lrk net[13]. Similarly, the orthorhombic Zr-chain-based MOF, PCN-226, crystallizing in *Ibam*, was found to possess the previously unreported ztt topology[14]. More recently, four orthorhombic 3D COFs were synthesized with the novel fmj topology[15]. There are several other previously unreported low-symmetry nets, including the monoclinic ljh[16], lla[17], and fit[18] topologies. These examples suggest that complex low-symmetry topologies remain experimentally accessible, whereas their scarcity in computational databases likely reflects, at least in part, the difficulty of efficiently exploring their search spaces rather than an intrinsic lack of possible structures.

In this study, we suggest a different viewpoint: rather than treating computational topology discovery primarily as a sequential enumeration problem, we formulate it as a combinatorial optimization problem over graph connectivity under crystallographic constraints (Figure 1b). This perspective is attractive because many graph-based optimization problems are NP-hard, with discrete search spaces that grow combinatorially with problem size and can be naturally formulated as Hamiltonian optimization problems[19, 20]. Quantum computing has emerged as a promising framework for such problems because it searches for low-energy solutions of a problem Hamiltonian representation. Recent work has shown that quantum algorithms can be coupled with materials-design workflows, for example in lattice optimization for high-entropy alloys[21] and for several different material design applications[22-24]. In parallel, quantum algorithms have also been proposed for graph problems closely related to topology analysis, such as subgraph isomorphism, further motivating the use of quantum optimization for connectivity-based materials problems[25].

Motivated by these developments, we propose Quantum Computing-based Crystalline Topology Design (QCTD), a hybrid framework that treats crystalline topology discovery as a Hamiltonian optimization problem followed by classical crystallographic reconstruction. QCTD encodes periodic graph connectivity and crystallographic constraints in a quantum Hamiltonian such that valid candidate connectivities correspond to ground states (Figure 1b). Classical post-processing evaluates these candidates and generates a crystallographic representation when a compatible embedding is found (Figure 1c). The applicability of QCTD was evaluated for both the reproduction of known crystalline topologies and the discovery of previously unreported topology candidates. Using the Sampling Variational Quantum Eigensolver (Sampling VQE) implemented in IBM Qiskit[26], QCTD successfully reproduced four reference nets (hcb, bcu, kgd, and sdb) through noiseless simulations and classical reconstruction. More importantly, by targeting coordination-number combinations absent from the low-symmetry binodal subset of the RCSR database, QCTD identified two potentially novel orthorhombic binodal topologies, qctd-1 and qctd-2. These findings highlight the potential of QCTD for the rational design of new crystalline networks in underexplored regions of topology space without requiring predefined parent topologies.

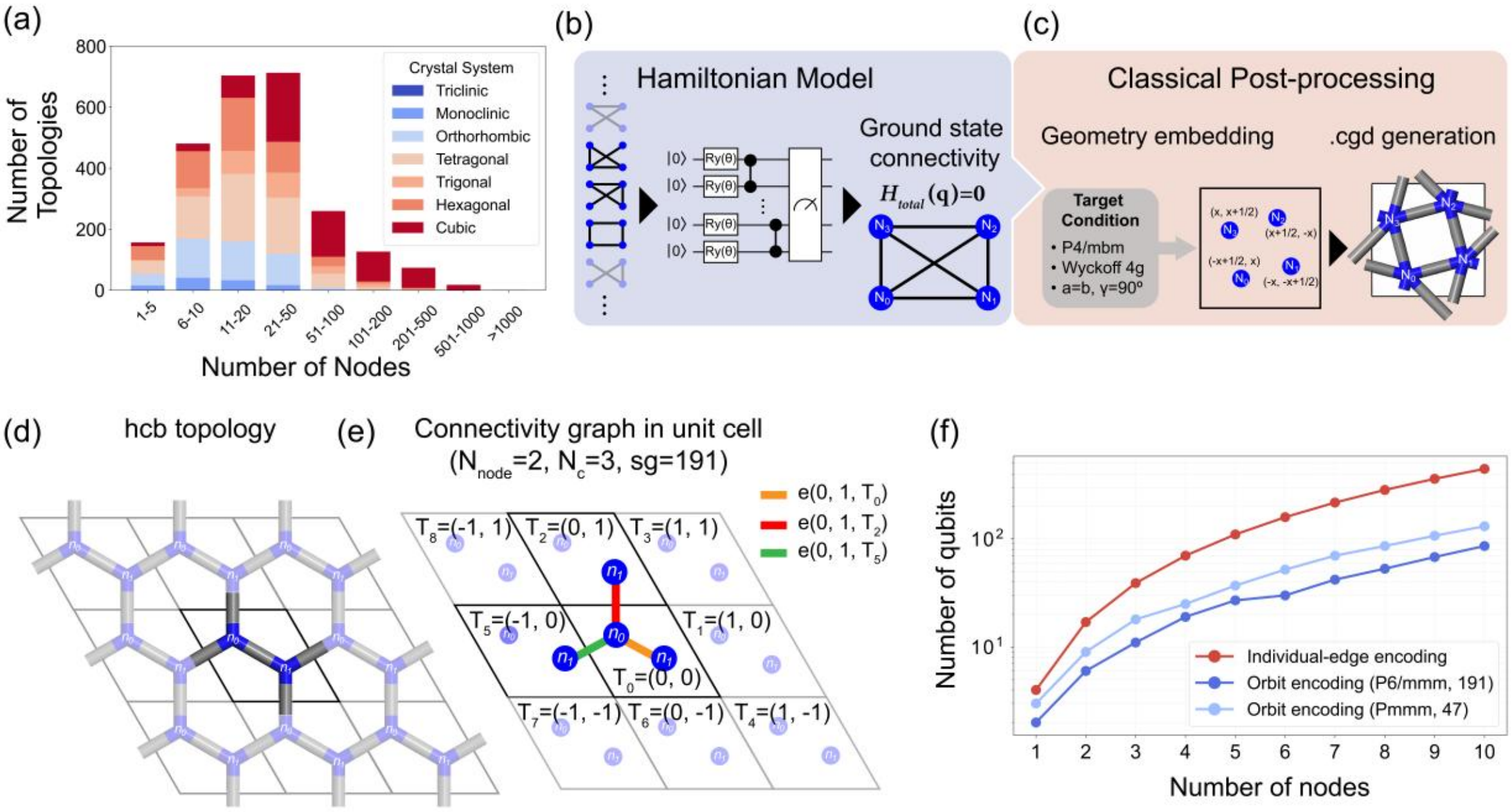

**Figure 1.** Motivation, workflow, and symmetry-based qubit encoding for quantum computing-based crystalline topology design (QCTD). **(a)** Distribution of crystalline topologies in the RCSR database as a function of the number of nodes per unit cell and crystal system. Blue shades represent low-symmetry crystal systems (triclinic, monoclinic, and orthorhombic), whereas orange-to-red shades represent higher-symmetry crystal systems (tetragonal, trigonal, hexagonal, and cubic). **(b)** Hamiltonian-based connectivity search in QCTD. Candidate periodic quotient-graph connectivities are encoded as quantum states and evaluated using the total Hamiltonian cost. **(c)** Classical post-processing for crystallographic reconstruction of the selected connectivity. **(d)** Periodic hcb topology with the reference unit cell and its local connectivity highlighted. Nodes and edges are shown in blue and gray, respectively. **(e)** Candidate connectivity graph for $N_{node} = 2, N_c = 3, sg = 191$ within the nine-cell translation window. The three symmetry-equivalent edges $e(i,j,T_0), e(i,j,T_2),$ and $e(i,j,T_5)$, shown in orange, red, and green, respectively, constitute the orbit $O_0$ and are collectively encoded by one orbit qubit, $q_0$. **(f)** Number of topology-defining qubits required by individual-edge encoding and orbit encoding under *Pmmm* (No. 47) and *P6/mmm* (No. 191) symmetry.

# Results

## *I.* Qubit representation of crystalline connectivity

A crystalline topology can be represented as a periodic graph in which crystallographic nodes are connected by edges across a periodic lattice. To encode this connectivity on a quantum computer, we introduce binary orbit qubits, $q_k$, where each qubit represents an edge orbit, $O_k$, consisting of all periodic edges that are equivalent under the prescribed crystal symmetry. The state of an orbit qubit is defined as

$$\mathrm{q_k} = \left\{\begin{matrix} 1, O_k \ is \ present \\ 0, O_k \ is \ absent \end{matrix}\right\} \quad (1)$$

Thus, a single orbit qubit does not represent an individual edge, but rather the simultaneous presence or absence of an entire symmetry-equivalent set of edges. The candidate connectivity space is specified by three user-defined variables: (1) the number of nodes in the unit cell, $N_{node}$**,** (2) the target coordination number of node *i*, $N_{c,i}$, and (3) the space group number (Table S2). The user may specify a Wyckoff assignment or use the compatible default selected by the algorithm. For a given Wyckoff-position assignment, each periodic edge, $e = e(i, j, T)$, connects node $i$ in the reference unit cell to node $j$ in the unit cell specified by the lattice-translation vector $T$.

To illustrate how an edge orbit is constructed, we consider the two-dimensional hcb topology. The hcb net consists of two nodes in a hexagonal unit cell, denoted as $n_0$ and $n_1$, with each node connected to three neighboring nodes (Figure 1d). For the qubit mapping, $n_0$ and $n_1$ are assigned to the $2c$ Wyckoff position of *P6/mmm*. Initial enumeration within the nine-cell translation window yields 17 distinct seed edges (Note S1). Application of the in-plane symmetry operations to the seed edge $e(0, 1, (0, 0))$ generates the three symmetry-equivalent edges constituting orbit $O_0$ (Figure 1e and Table S4). These three periodic edges are represented collectively by a single orbit qubit, $q_0$. According to equation 1, $q_0 = 1$ simultaneously activates all three edges belonging to $O_0$, whereas $q_0 = 0$ removes all three. Repeating this symmetry classification for the 17 in-window seed edges produces six distinct edge orbits, $O_0, \ldots, O_5$, containing a total of 27 unique edge members (Table S5). The additional edges arise from symmetry operations that generate equivalent edges outside the initial translation window (Note S2).

Orbit encoding thus preserves the prescribed crystal symmetry while reducing the number of topology-defining qubits. Figure 1f illustrates this effect, assuming $N_c = 3$. At $N_{node} = 10$, individual-edge encoding requires 445 topology qubits, whereas orbit encoding only requires 131 qubits for *Pmmm* ($sg = 47$) and 86 qubits for the higher-symmetry *P6/mmm* space group ($sg = 191$), corresponding to reductions of 70.6% and 80.7%, respectively. Note that these values exclude the auxiliary qubits required for Hamiltonian construction, discussed in the following section.

## *II*. Crystalline topology Hamiltonian model design

Following the orbit-qubit representation, the Hamiltonian model was constructed as a sum of three penalty terms designed to favor valid crystalline topologies and penalize unphysical graph assignments. We constructed two formulations of the QCTD Hamiltonian, referred to as the Full and Reduced Hamiltonians. Both formulations use the same degree and dimension cost terms but differ in how node connectivity is imposed (Figure 2). The two formulations can therefore be written in the common form

$$H_{total}^{(m)} = H_{degree} + H_{dimension} + H_{connectivity}^{(m)} \qquad m \in \{full, red\} \qquad (2)$$

where each term is non-negative and penalizes violation of a corresponding topological requirement. The relative weights of the three terms were determined as described in Methods.

The degree cost term, $H_{degree}$, enforces the user-defined node coordination number, $N_{c,i}$, of each crystallographic node $i$. In a periodic graph, the coordination number of a node is the number of edge endpoints incident on that node. Because a single orbit qubit $q_k$ simultaneously activates all symmetry-equivalent edges belonging to orbit $O_k$, selection of one orbit ($q_k = 1$) can contribute more than one connection to a given node. We therefore define $D_{i,k}$ as the degree contribution of orbit $O_k$ to node $i$. To define $D_{i,k}$, we first consider a single periodic edge $e(u, v, T)$, where $u$ and $v$ denote the node indices at its two endpoints. The contribution $d_i(e)$ of this edge to the coordination number of node $i$ is the number of endpoints with index $i$.

$$d_i(e) = \begin{cases} 2, u = v = i \\ 1, u \neq v \ and \ i \in \{u, v\} \\ 0, i \notin \{u, v\} \end{cases} \qquad (3)$$

A periodic self-edge, $e(i, i, T)$, connects node $i$ to its own periodic image in another unit cell. Both endpoints therefore have index $i$, giving $d_i(e) = 2$ (Figure 2a(i)). In contrast, an inter-node edge, $e(u, v, T)$ with $u \neq v$, contributes one to the coordination number of each endpoint, giving $d_u(e) = 1$ and $d_v(e) = 1$(Figure 2a(ii)). For either type of edge, $d_i(e) = 0$ if neither endpoint has index $i$.

The total degree contribution of an orbit is then obtained by summing the contributions from all edges belonging to that orbit:

$$D_{i,k} = \sum_{e \in O_k} d_i(e) \qquad (4)$$

As a result, the degree cost term, $H_{degree}$, is defined as

$$H_{degree} = \sum_{i=0}^{N_{node}-1} ( \sum_{k=0}^{N_{orbit}-1} D_{i,k} q_k - N_{c,i} )^2 \qquad (5)$$

Accordingly, $H_{degree} = 0$ only when the selected combination of edge orbits reproduces the prescribed coordination number for every node. For the hcb topology, each of the three periodic self-edges incident on $n_0$ in $O_4$ contributes two to its coordination number, giving $D_{0,4} = 6$. In contrast, the three inter-node edges in $O_0$ each contribute one, yielding the prescribed coordination number of three (Figure 2a).

The dimension cost term, $H_{dimension}$, guides the search toward edge selections that can support the target periodic dimensionality. Here, dimensionality describes the number of independent lattice directions along which a connected component of the network extends periodically. For example, a 1D topology extends along one independent lattice direction, a 2D topology extends along two independent directions, whereas a 3D topology extends along all three independent lattice directions. For a given periodic network, the dimensionality of each connected component is determined from the rank of the cycle sums of its quotient graph[27]. In QCTD, however, the constituent cycles depend on the combination of selected edge orbits. An exhaustive evaluation of periodic dimensionality over all possible orbit combinations would involve up to $2^{N_{orbit}}$ connectivity configurations[8, 28], while explicitly encoding the simultaneous selection of multiple orbits constituting a cycle can introduce higher-order interactions requiring quadratic reformulation[29].

Since each cycle sum is a linear combination of the lattice-translation vectors of its constituent edges, a network can extend periodically in $d$ independent directions only if the selected edge-translation vectors collectively span at least $d$ independent directions. We therefore introduce an edge-translation rank criterion to guide the Hamiltonian optimization toward candidate connectivities capable of supporting the target dimensionality and to reduce the number of candidates requiring subsequent cycle-based evaluation. For each orbit $O_k$, the edge-translation rank, $R_k$, is defined as the rank of the lattice-translation vectors of its constituent edges. For a target dimensionality $d$, the set of orbit indices satisfying the rank criterion for a target dimensionality, $\mathcal{D}_d$, are defined as

$$R_k = rank \, \{T | e(i, j, T) \in O_k\}, \qquad \mathcal{D}_d = \{k \mid R_k \geq d\} \quad (6)$$

For the 2D hcb topology, the two non-zero translation vectors of $O_0$ are linearly independent, giving $R_2 = 2$ (Figure 2b). The single-orbit formulation requires the selection of at least one orbit with an index belonging to $\mathcal{D}_d$. The dimension cost term is therefore defined as

$$H_{dimension} = [\sum_{k \in \mathcal{D}_d} q_k - 1 - \sum_{\beta=0}^{B_{dim}-1} 2^{\beta} y_{\beta}^{dim}]^2 \tag{7}$$

where $y_{\beta}^{dim}$ denotes an auxiliary qubit representing the excess number of selected orbits beyond the required minimum of one. The auxiliary-qubit requirements and the extension to combinations of lower-rank orbits are described in Note S3. The actual periodic dimensionality of each candidate is subsequently verified during classical post-processing (Section III).

The connectivity cost, $H_{connectivity}$, ensures connection criterion among the crystallographic nodes. Unlike the degree and dimension cost terms, the connectivity constraint is formulated differently in the Full and Reduced Hamiltonian models. For a periodically connected topology, at least one selected inter-node edge must connect the two groups for every such division; otherwise, the nodes can be separated into disconnected components (Figure 2c). In the Full Hamiltonian, node connectivity is explicitly evaluated by dividing the $N_{node}$ crystallographic nodes into every possible pair of non-empty groups. We denote each unique division by a node partition $S|\bar{S}$, where $S$ is a subset of nodes and $\bar{S}$ contains the remaining nodes. For each partition $S|\bar{S}$, at least one selected inter-node edge must connect the two groups (Figure 2c). Accordingly, we define a crossing coefficient, $A_{S,k}$, which is equal to one if orbit $O_k$ contains an inter-node edge crossing the partition $S|\bar{S}$ and zero otherwise. The Full connectivity cost is therefore defined as

$$H_{connectivity}^{full} = \sum_{S \in \mathcal{C}} [\sum_{k=0}^{N_{orbit}-1} A_{S,k} q_k - 1 - \sum_{\beta=0}^{B_{conn}-1} 2^{\beta} y_{S,\beta}^{conn}]^2 \tag{8}$$

where $\mathcal{C}$ denotes the set of all unique node partitions and $y_{S,\beta}^{conn}$ is an auxiliary qubit required for partition $S|\bar{S}$. A zero connectivity cost ensures that all crystallographic nodes are connected in the quotient graph, in which each node and its periodic copies are represented by a single vertex. Whether the resulting periodic structure constitutes a single connected net is further examined during classical post-processing (Section III). Although the Full Hamiltonian explicitly enforces node connectivity, the number of unique node partitions increases as $2^{N_{node}-1} - 1$, resulting in a rapidly increasing auxiliary-qubit requirement with the number of crystallographic nodes (Note S3).

To enable QCTD calculations within the limited logical-qubit resources of current quantum hardware, we additionally constructed the Reduced Hamiltonian as a constrained, qubit-efficient formulation of the general Full Hamiltonian. The Reduced Hamiltonian replaces the exhaustive connectivity criterion with a fixed condition on the number of intra-cell inter-node edges. Specifically, the number of selected zero-translation inter-node edges, $e(i, j, 0)$ with $i \neq j$, is constrained to $N_{node} - 1$. This condition is motivated by the minimum number of edges required to connect $N_{node}$ nodes. Because an orbit may contain one or more such intra-cell edges, we define $C_k$ as the number of zero-translation inter-node edges contained in orbit $O_k$ by $C_k = |\{e(i,j,0) \in O_k | i \neq j\}|$.The Reduced connectivity cost is then defined as

$$H_{connectivity}^{red} = [\sum_{k=0}^{N_{orbit}-1} C_k q_k - (N_{node} - 1)]^2 \qquad (9)$$

The edge count thus serves as a proxy for connectivity. For the hcb topology, selection of any one of the four inter-node edge orbits, $O_0$ to $O_3$, satisfies the Full connectivity constraint, whereas only $O_0$ contains the intra-cell inter-node edge required by the Reduced Hamiltonian (Table S5).

The Reduced Hamiltonian therefore eliminates the auxiliary qubits associated with the connectivity constraint at the expense of restricting the accessible connectivity patterns. This reduction is obtained at the expense of generality: whereas the Full Hamiltonian enables any inter-node connectivity pattern that connects nodes in the finite quotient graph, the Reduced Hamiltonian searches the subset of configurations satisfying the prescribed intra-cell edge condition. The Reduced Hamiltonian should therefore not be interpreted as a replacement for the general Full formulation, but rather as a hardware-oriented constrained formulation that trades accessible connectivity space for qubit efficiency. This trade-off enables QCTD to be evaluated for structurally larger benchmark systems within the resource limitations of current quantum hardware.

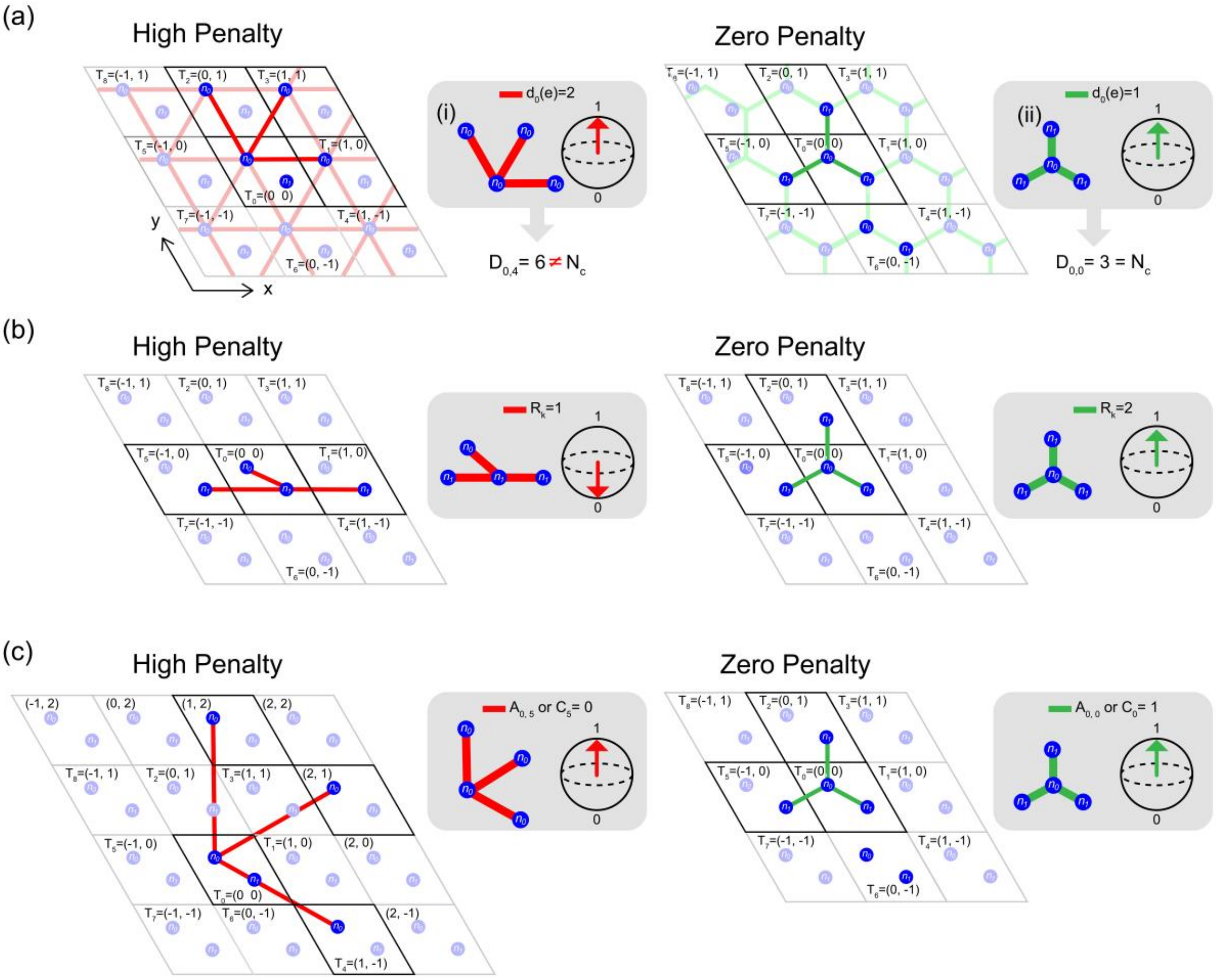

**Figure 2.** Schematic illustration of the three penalty terms in the crystalline topology Hamiltonian. In each row, red and green represent high- and zero-penalty configurations, respectively, with pale edges showing their periodic repetitions. **(a)** Degree penalty, $H_{degree}$. The three periodic self-edges incident on node $n_0$ in $O_4$ each contribute two to its coordination number giving $D_{0,4} = 6 \neq N_c$. In contrast, the three inter-node edges in $O_0$ contribute one to the coordination number of $n_0$, giving $D_{0,0} = 3 = N_c$. **(b)** Dimension penalty, $H_{dimension}$. A rank-1 orbit ($R_k = 1$) spans only one lattice direction and is penalized for a two-dimensional target, whereas a rank-2 orbit ($R_k = 2$) spans two independent directions and has zero-dimension cost. **(c)** Connectivity penalty, $H_{connectivity}$. When $O_5$ alone is selected, each node connects only to periodic copies of itself, as illustrated by the three red edges at $n_0$. No edge joins $n_0$ and $n_1$, so the connectivity penalty is positive in both Full ($A_{0,5} = 0$) and Reduced ($C_5 = 0$) Hamiltonians. When $O_0$ is selected, one of its edges connects $n_0$ and $n_1$ within the reference cell, giving zero connectivity penalty in both formulations satisfy it ($A_{0,0} = 1$ and $C_0 = 1$).

## *III*. Classical post-processing for crystallographic data construction

The periodic connectivity obtained from the quantum algorithm is subsequently subjected to classical post-processing to determine whether the selected edge orbits can be geometrically reconstructed as a single periodic net with the prescribed crystallographic symmetry. Since lattice translations along successive edges can cancel, satisfying the edge-translation rank criterion in equation 6 does not necessarily guarantee the target periodic dimensionality (Figure S3). The periodic dimensionality of each connected component is therefore determined from the rank of its cycle sums, which give the net lattice translations along closed paths in the quotient graph[27]. Only candidates with the target periodic dimensionality and a single connected periodic net are retained for geometric reconstruction.

Geometric reconstruction then begins by assigning the $N_{node}$ crystallographic nodes of each retained candidate to Wyckoff positions of the target space group. The Wyckoff positions are either specified by the user or identified by enumerating combinations whose multiplicities sum to $N_{node}$, and that are compatible with the prescribed coordination numbers (Figure 3a). For the hcb topology, the two nodes occupy the $2c$ Wyckoff position of *P6/mmm* (Table S6). Since the fractional coordinates of both nodes are fixed by symmetry and the hexagonal lattice requires $a = b$ and $\gamma = 120°$, only one independent lattice parameter, $a$, is required for geometric optimization (Figure 3b).

For each Wyckoff-position assignment, the Cartesian length of a selected periodic edge $e(i, j, T)$ is given by

$$l_{ij,T} = \|(r_j + T - r_i)L\| \qquad (10)$$

Where $r_i$ and $r_j$ are the fractional coordinates of nodes $i$ and $j$, respectively, and $L$ is the lattice matrix. While preserving the selected periodic edge set $E$, the independent lattice parameters and free Wyckoff positional parameters are optimized by minimizing the geometry loss

$$L_{geom} = L_{edge} + P_{collision} = \frac{1}{|E|} \sum_{e(i,j,T) \in E} (l_{ij,T} - l_{ref})^2 + P_{collision}, \qquad l_{ref} = 1 \qquad (11)$$

Here, the common reference length, $L_{edge}$, establishes the geometric scale of the topology, while $P_{collision}$ penalizes configurations in which the minimum periodic separation between distinct nodes falls below a predefined threshold (Methods). For each Wyckoff-position assignment, the optimized geometry with the lowest $L_{geom}$ among eight independent optimization runs is retained for subsequent geometric validation (Figure 3c). The resulting crystallographic embeddings satisfying the validation criteria are written in Crystal Graph Data (.cgd) format (Figure 3d) for visualization and subsequent topology analysis using Systre[30] and PORMAKE[31].

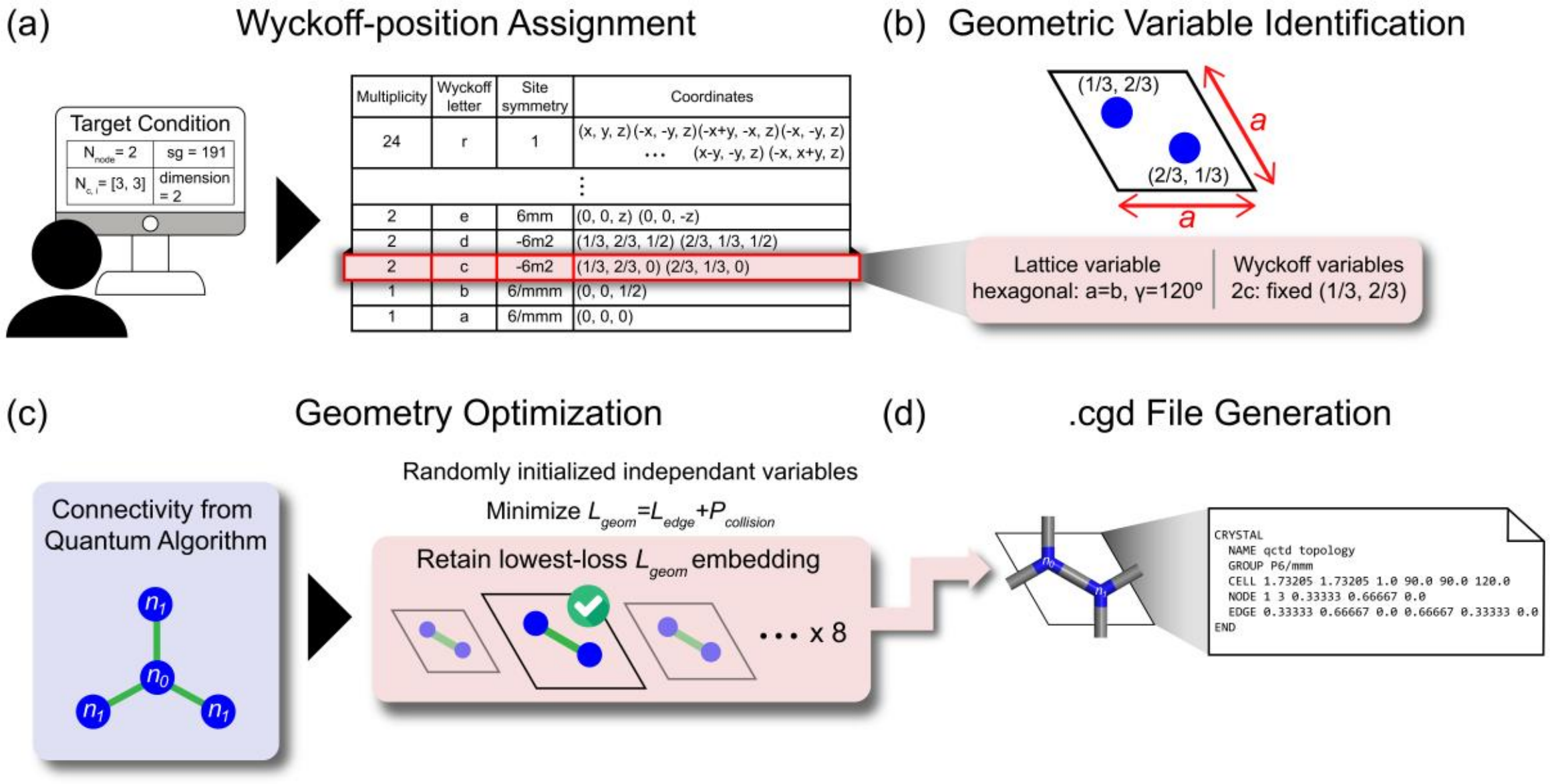

**Figure 3.** Classical post-processing for crystallographic reconstruction. **(a)** Wyckoff position assignment based on the target conditions specified by the user. **(b)** Identification of independent lattice and positional variables permitted by the selected space group and Wyckoff position. **(c)** Multi-start optimization of these variables using connectivity information from the quantum algorithm by minimizing $L_{geom}$, followed by selection of the lowest-loss embedding. **(d)** Generation of the crystallographic connectivity in .cgd format.

## *IV*. Reproducibility of the QCTD framework for crystalline topologies

We selected four known topologies to examine the reproducibility of both QCTD Hamiltonian formulations across different structural dimensionalities, coordination environments, and crystallographic symmetries. The Full Hamiltonian was evaluated using the two-node hcb and bcu nets, whereas the Reduced Hamiltonian was evaluated using the three-node kgd and sdb nets (Note S4 and Table S7). For each benchmark, the QCTD Hamiltonian was expressed as a quadratic unconstrained binary optimization (QUBO) problem and converted into an Ising Hamiltonian using the standard mapping $q_k = (1 - Z_k)/2$. Following previously employed in Hamiltonian-based reticular-material design[32], we used Sampling Sampling VQE implemented in IBM Qiskit[26] to optimize a shallow TwoLocal ansatz (Figure S4a). The circuit parameters were optimized using a conditional value-at-risk (CVaR) objective with $\alpha = 0.2$, corresponding to the mean Hamiltonian cost of the lowest-energy 20% of the samples (Figure S4b). Because all four validation Hamiltonians possess zero-cost solutions, the probability of measuring $H_{total}(q) = 0$ provides a direct measure of the ground-state sampling performance.

Because VQE optimization requires repeated quantum-circuit evaluations, we used two complementary calculations to assess hardware performance within the available quantum execution resources. We first performed VQE optimization on IBM’s quantum processor, ibm_fez, for hcb, the benchmark requiring the fewest logical qubits, to examine whether the QCTD Hamiltonian can guide parameter optimization using real quantum hardware measurement feedback (Note S6 and Figure S8). The quantum hardware optimization closely followed the convergence trend observed in the classical simulations. For the broader comparison across all four benchmarks, we optimized the circuit in noiseless classical simulations and subsequently transferred to ibm_fez without further parameter optimization (Figure 4). This comparison assessed whether the optimized sampling distributions were retained under experimental device conditions.

For the Full Hamiltonian, hcb exhibited the highest zero-cost probability among all four benchmarks, reaching 54.82% in the noiseless simulation and 43.33% on ibm_fez (Figure 4a). The three-dimensional bcu case similarly showed a dominant zero-cost peak, with a probability of 39.60% in the noiseless simulation and 34.56% on hardware (Figure 4b). The Reduced Hamiltonian also successfully identified the zero-cost ground states for the three-node kgd and sdb benchmarks. For kgd, the zero-cost probability reached 36.38% in the noiseless simulation and remained dominant at 26.64% following hardware execution (Figure 4c). More notably, the orthorhombic sdb benchmark yielded zero cost in 32.67% of the noiseless simulation shots despite its use of 24 logical qubits, the largest number among the four benchmarks (Figure 4d). Although the decrease in its ground-state probability on real quantum hardware is more pronounced than for the other systems, zero remains the most frequently measured Hamiltonian cost, accounting for 17.14% of the hardware shots.

Across all four cases, the hardware distributions are broader than their corresponding noiseless distributions and exhibit reduced ground-state probabilities, as expected from finite-shot statistics, gate errors, decoherence, and other device noise. Nevertheless, the principal features of the classical distributions are preserved: (1) the zero-cost bitstrings remain dominant, and (2) many of the higher-energy probability peaks occur at similar Hamiltonian values in both calculations (Figure 4). More importantly, classical post-processing of the distinct zero-cost bitstrings sampled in the noiseless simulations yielded one valid crystallographic embedding for each benchmark (Table S8), and the resulting .cgd structures successfully reproduced all four reference nets (Figure S6). Taken together, these results provide a proof-of-concept validation of the QCTD framework, showing that crystallographic design constraints can be encoded in the proposed Hamiltonians and that zero-cost states can be sampled on current quantum hardware across structurally distinct benchmark systems.

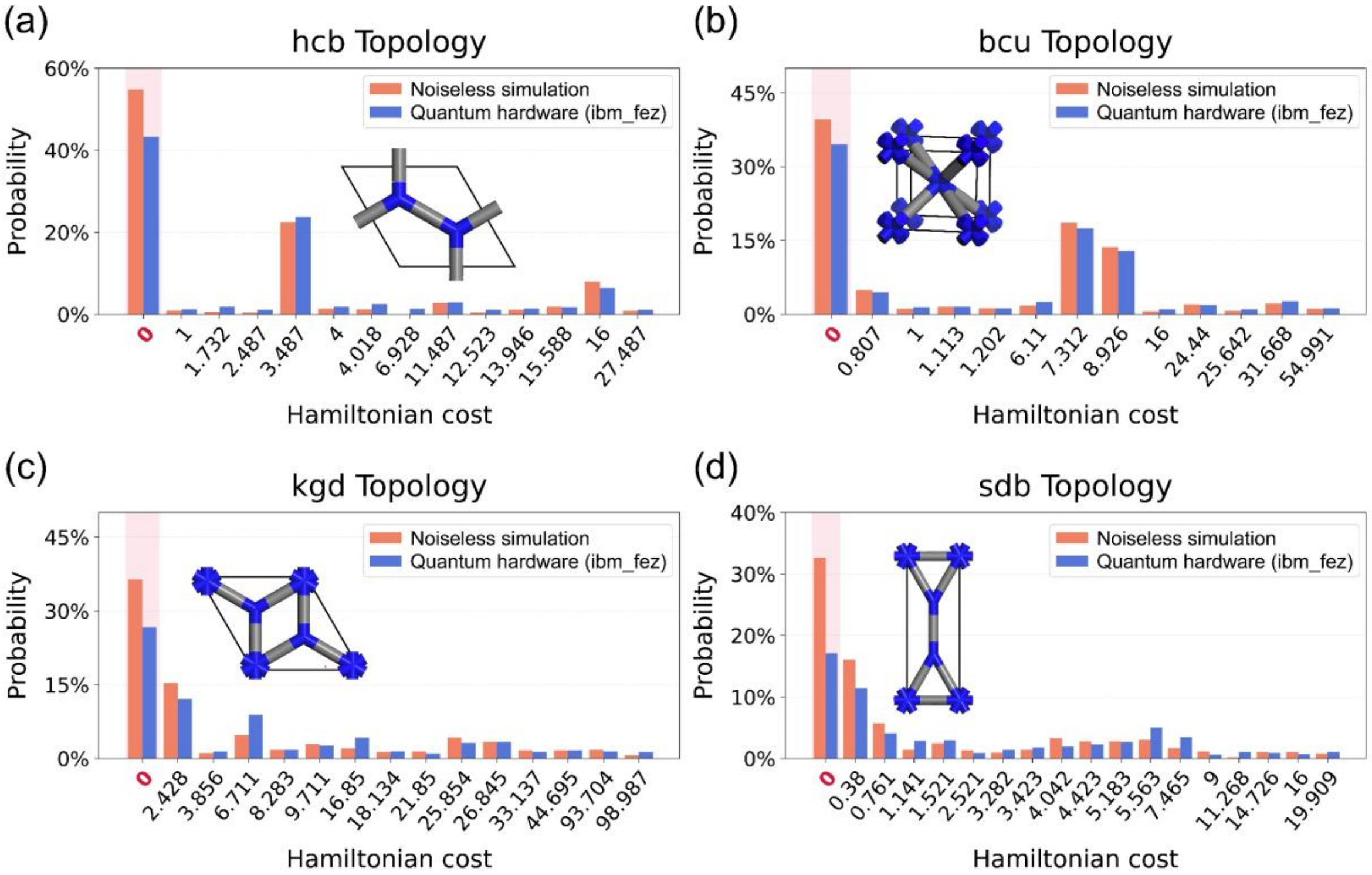

**Figure 4.** Shot-based probability distributions of Hamiltonian costs obtained from noiseless Sampling VQE simulations and IBM quantum hardware (ibm_fez) for four representative crystalline topologies. The inset in each panel shows the target periodic node-edge connectivity that the corresponding Hamiltonian seeks to reproduce as a zero-cost ground-state solution. Nodes and edges are shown in blue and gray, respectively. **(a)** hcb and **(b)** bcu using the Full Hamiltonian, **(c)** kgd and **(d)** sdb using the Reduced Hamiltonian. The shaded bin highlights the total probability of all sampled bitstrings with zero Hamiltonian cost.

## *V.* Applicability of the QCTD framework for novel topology discovery

To investigate the applicability of QCTD to the discovery of previously unreported crystalline topologies, a rational design strategy was developed to target underrepresented combinations of crystal symmetry and node coordination in the RCSR database examined in this study (Figure 1a). Particular attention was given to three-dimensional binodal topologies with two distinct node types having different coordination numbers. Such topologies provide the simplest framework for combining building units with different connectivities[33], and are consistent with the preference of ToposPro’s Topological Types Database (TTD) for nets with few topologically distinct node types[34]. Restricting the coordination numbers to the range of 3-8 yielded 15 possible coordination-number combinations (Table S11). Among these combinations, (6, 7) and (7, 8) were the only two represented in higher-symmetry crystal systems (space groups 75-230) but absent from the low-symmetry subset (space groups 1-74) of the RCSR database. These two combinations were therefore selected as design targets to investigate whether alternative periodic connectivities could be identified under lower crystallographic symmetry.

Since each periodic edge contributes two to the sum of the node coordination numbers, the total coordination number within a unit cell must be even (equation 3). The smallest unit cell satisfying this requirement therefore contains three nodes, with coordination numbers of [6, 7, 7] or [8, 7, 7]. Across the 74 low-symmetry space groups, 270 Wyckoff assignments were identified in which the seven-coordinated nodes occupied a position of multiplicity two and the remaining node a position of multiplicity one. The candidate Wyckoff combinations were further restricted based on the local coordination geometry of the two crystallographically distinct node types. In reticular chemistry, the coordination geometry and symmetry of building units provide important design principles for identifying suitable framework topologies[35-37]. Accordingly, Wyckoff combinations were considered in which a single symmetry-equivalent edge orbit could connect the node of multiplicity one (X) to neighboring nodes of multiplicity two (Y) to form a three-dimensional coordination polyhedron centered on X. To reduce the qubit requirements, initial edge enumeration was restricted to the reference cell and its six axial neighbors (Figure S10). After removing equivalent Hamiltonian settings, we selected the three configurations requiring the fewest qubits for each coordination assignment (Note S7 and Table S12). The resulting six design conditions comprise three Wyckoff combinations in *Pmmm* (No. 47) for [8, 7, 7] and three in *P222* (No. 16) for [6, 7, 7], with total qubit requirements ranging from 28 to 37 (Table 1).

**Table 1.** Selected crystallographic design conditions and corresponding qubit requirements for the discovery of low-symmetry binodal topologies using QCTD. Each design setting specifies the target node coordination numbers, space group, and Wyckoff-position combination for a three-node unit cell. The total number of qubits includes both edge-orbit and auxiliary qubits required for the Full Hamiltonian constructed using the seven-vector translation window shown in Figure S10.

| Design Condition | Node coordination numbers | Space group | Wyckoff positions | Total number of qubits |
| --- | --- | --- | --- | --- |
| A1 | [8, 7, 7] | *Pmmm* (No. 47) | 1b + 2l | 28 |
| A2 | [8, 7, 7] | *Pmmm* (No. 47) | 1a + 2j | 31 |
| A3 | [8, 7, 7] | *Pmmm* (No. 47) | 1a + 2l | 33 |
| B1 | [6, 7, 7] | *P222* (No. 16) | 1a + 2j | 35 |
| B2 | [6, 7, 7] | *P222* (No. 16) | 1b + 2l | 35 |
| B3 | [6, 7, 7] | *P222* (No. 16) | 1a + 2l | 37 |

For topology discovery, sampling diverse ground-state configurations is particularly important because different zero-cost bitstrings can represent distinct periodic connectivities. As a high zero-cost probability may arise from repeated observations of only a few ground states[38-40], the penalty weight set yielding the largest number of distinct zero-cost bitstrings across the three calibration runs was selected for each design condition (Note S8, Table S13). Previous studies on variational quantum optimization have exploited measurements collected throughout the optimization to identify optimal solutions and preserve diverse candidate configurations [41-43]. Following this approach, we retained all distinct zero-cost bitstrings sampled over the 200 SPSA iterations of each noiseless Sampling VQE calculation to capture multiple degenerate ground states of the Full Hamiltonian (Figure 5a).

Figure 5a shows the cumulative number of distinct zero-cost bitstrings sampled during the 200 SPSA iterations for each of the six design conditions. For the [8, 7, 7] coordination assignment, 31, 29, and 105 distinct zero-cost bitstrings were obtained for A1, A2, and A3, respectively. For the [6, 7, 7] coordination assignment, the corresponding numbers were 151, 178, and 305 for B1, B2, and B3, respectively. A total of 799 distinct zero-cost bitstrings were collected across the six design conditions during optimization. Independent measurements of the final optimized circuits yielded three additional bitstrings for B3, bringing the total number of candidates subjected to classical post-processing to 802. Of the 591 candidates satisfying both the periodic dimensionality and single-net connectivity requirements, 543 exhibited unavoidable edge-center collisions and 45 failed other geometric validation criteria (Table S14). Consequently, three valid .cgd structures were obtained, two from A3 and one from B3. Comparison of their Systre keys[30] revealed that the two A3 structures represented the same periodic topology, whereas B3 yielded a topologically distinct net. Neither net could be identified in RCSR[7], EPINET[8], the CrystalNets reference archive[44] or the ToposPro’s TTD[45, 46]. The two potentially novel orthorhombic binodal topologies, hereafter designated as qctd-1 (A3) and qctd-2 (B3), exhibit the targeted coordination-number combinations of (7, 8) and (6, 7), respectively (Figure S11).

To evaluate the sampling performance of QCTD on quantum hardware for these two design conditions, the circuit parameters optimized in the noiseless simulations were transferred directly to ibm_fez, as described in Section IV. For A3, comprising 33 logical qubits, the zero-cost probability was 1.92% in the noiseless simulation and 1.23% on ibm_fez (Figure 5b). For B3, comprising 37 logical qubits, the corresponding probabilities were 0.064% and 0.043%, respectively (Figure 5c). The hardware measurements reproduced the overall shapes of the simulated Hamiltonian cost distributions, with the most probable Hamiltonian cost ranges remaining consistent for both design conditions, supporting the reproducibility of the QCTD calculations on quantum hardware.

Lastly, the local coordination environments of these novel topology candidates were examined to assess their potential for experimental realization by analyzing 623 node building blocks in the PORMAKE database[31] derived from experimentally reported structures in the CoRE MOF database[47] (Table S15). Of these, 582 (93.4%) had coordination numbers ranging from three to eight, consistent with the coordination-number range adopted in the proposed rational design strategy. Although seven-connected building blocks were relatively uncommon, accounting for only five of the 623 building blocks, a comparison of the local connection geometries identified structural analogues for both crystallographically distinct node types in each candidate topology. Although local geometric compatibility alone does not support the experimental feasibility of the resulting frameworks, these analysis results could be a good starting point for selecting suitable building units for their realization. Experimental precedents for both coordination-number combinations have also been reported, including a three-dimensional (7, 8)-connected polyoxometalate-based MOF constructed from twin Wells-Dawson clusters[48] and a (6, 6, 7)-connected Cd(II)-based MOF constructed from trinuclear cadmium clusters[49]. Taken together, these results demonstrate the the potential of QCTD to guide the rational design of low-symmetry frameworks with previously unexplored combinations of node coordination and crystal symmetry.

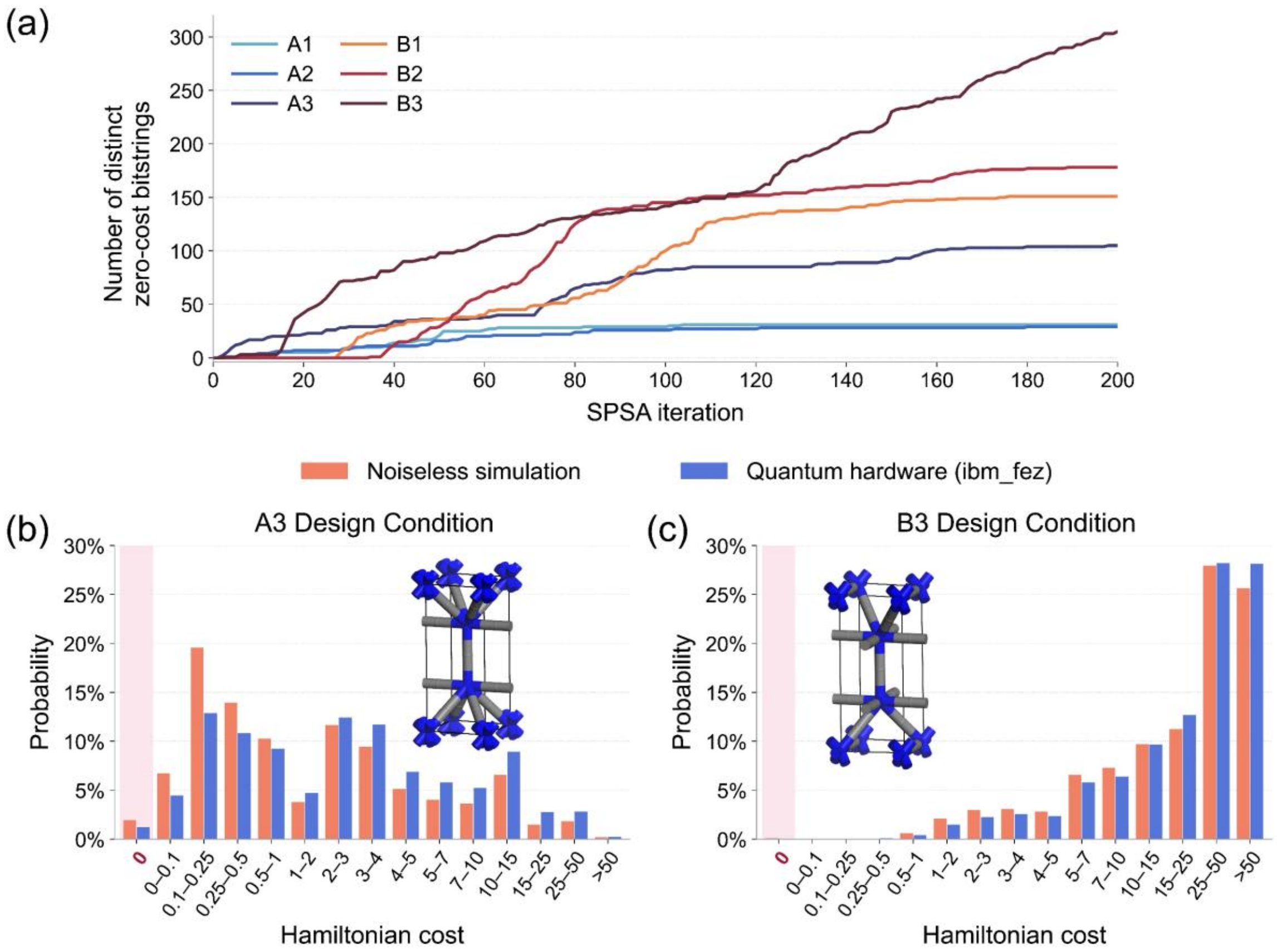

**Figure 5.** Sampling VQE results for the six crystallographic design conditions. **(a)** Cumulative number of distinct zero-cost bitstrings observed during VQE optimization. Shot-based probability distributions of the Full Hamiltonian cost obtained from independent measurements of the optimized circuits for **(b)** A3 and **(c)** B3. The shaded bars indicate the total probability of sampling a zero-cost bitstring. The insets show **(b)** qctd-1 and **(c)** qctd-2, reconstructed from zero-cost bitstrings collected during optimization.

## Discussion

In this work, we developed QCTD, a hybrid quantum-classical framework that formulates crystalline topology design as a symmetry-constrained Hamiltonian optimization problem. Using noiseless Sampling VQE simulations and classical crystallographic reconstruction, we reproduced all four reference nets and identified two potentially novel orthorhombic binodal topologies, qctd-1 and qctd-2. The execution of the optimized circuits on IBM quantum hardware also yielded zero-cost solutions for all four benchmarks and both design conditions associated with the candidate topologies. The observation that only three of the 802 zero-cost candidates obtained in the noiseless topology discovery calculations yielded valid crystallographic embeddings highlights the importance of sampling diverse ground states and subsequently assessing their crystallographic realizability.

A key challenge in extending QCTD to larger and more complex crystalline topologies is to reduce the qubit requirement while preserving the diversity of accessible connectivity patterns. The auxiliary-qubit requirement of the Full Hamiltonian increases rapidly with the number of crystallographic nodes, whereas the Reduced Hamiltonian limits the accessible connectivity patterns. One promising direction is to eliminate redundant connectivity constraints that are already satisfied through other Hamiltonian terms. Further reductions could be achieved by adapting iterative constraint generation approaches[50, 51], to introduce connectivity penalties only when corresponding violations are identified during classical validation. This would allow additional edge orbits to be encoded without increasing the total number of logical qubits, facilitating the exploration of more complex multinodal topologies.

Despite these limitations, the present formulation provides a foundation for extending quantum optimization toward previously unexplored crystalline connectivity spaces. Unlike approaches that begin from experimentally identified parent nets or predefined geometric constructions, QCTD defines candidate structures directly through symmetry-constrained connectivity variables. The identification of experimentally derived building blocks with local coordination geometries compatible with both qctd-1 and qctd-2 illustrates the potential relevance of this approach to materials design. The resulting .cgd structures can serve as inputs for framework construction tools such as PORMAKE[31], followed by atomistic calculations to assess structural and energetic stability. QCTD thus complements existing topology databases by enabling the rational design of candidate nets for combinations of building-unit connectivity and crystal symmetry that remain underexplored in reticular chemistry.

# Methods

## Classical post-processing

The connectivity graph obtained from the quantum calculation was converted into an explicit crystallographic representation by optimizing the symmetry-allowed geometric degrees of freedom for each retained Wyckoff-position assignment. Throughout this procedure, the periodic edge set selected by the quantum bitstring was kept fixed, while the independent lattice parameters and free Wyckoff positional parameters were optimized simultaneously. For each optimization run, all free geometric parameters were randomly initialized within their allowed bounds. Free Wyckoff positional parameters were bounded between 0 and 1 in fractional coordinates. Independent lattice lengths were constrained to $1 \leq a, b, c \leq 15$, whereas variable lattice angles were constrained to $60° \leq \alpha, \beta, \gamma \leq 120°$. The number of independent lattice parameters was determined by the crystal system of the target space group; symmetry-constrained lengths and angles were not treated as independent variables. For example, in a hexagonal lattice, $a = b$ and $\gamma = 120°$.

For a given trial geometry, the Cartesian length of each selected periodic edge was calculated from the corresponding fractional edge vector and lattice matrix (equation 10). The geometry was optimized by minimizing $L_{geom}$ defined in equation 11, with a reference length of $l_{ref} = 1.0$. The collision penalty for a trial geometry was assigned $P_0 = 10^5$ when the minimum separation between distinct nodes under periodic boundary conditions fell below $d_{tol} = 10^{-3}$ in fractional coordinates and to zero otherwise. Geometry optimization was performed using SciPy’s L-BFGS-B optimizer. For each Wyckoff-position combination, eight independent optimization runs were performed from randomly generated initial parameter sets, with a maximum of 3,000 L-BFGS-B iterations per run. The optimized geometry with the lowest final geometry loss was retained. The resulting geometry was subsequently checked for coordination consistency, degenerate edge geometries, edge-center collisions, and correct symmetry reconstruction of the selected edge orbits before being written in .cgd format. Each .cgd file contained the target space group, optimized unit-cell parameters, symmetry-independent node coordinates and coordination numbers, and one representative edge from each selected edge orbit.

## Sampling VQE Calculation for Quantum Circuit Parameter Optimization

For the four benchmarks in Section IV, circuit parameters were optimized using finite-shot simulations in Qiskit Aer without a device-noise model. The QCTD Hamiltonian contains separate penalty terms for node degree, connectivity, and periodic dimensionality, whose raw energy scales can differ depending on the target topology. We therefore determined the relative penalty weights using a two-stage calibration procedure before the final Sampling VQE calculation. In the first stage, each Hamiltonian component was independently converted to its Pauli-Z representation. Because the magnitudes of the resulting $Z$ and $ZZ$ coefficients differed among Hamiltonian components, their overall coefficient scales were calculated as $S_i = (\sum_{P \neq I} c_{i,P}^2)^{\frac{1}{2}}$, where $c_{i,P}$ denotes the coefficient of Pauli term $P$ in Hamiltonian component $i$. The dimensionality term was used as the reference scale, with its weight fixed to 1, and the initial degree and connectivity weights were set as

$$w_i^{(0)} = \frac{S_{dimension}}{S_i} \qquad (12)$$

This normalization provides initial penalty weights with comparable characteristic energy scales rather than allowing one Hamiltonian component to dominate simply because of differences in coefficient magnitude.

In the second stage, the normalized degree and connectivity weights were systematically varied around their initial values. Specifically, each initial weight was multiplied by a factor of 0.5, 1.0, or 2.0 as follows:

$$w_{degree} = f_{degree} w_{degree}^{(0)}, \qquad w_{connectivity} = f_{connectivity} w_{connectivity}^{(0)} \qquad (13)$$

where $f_{degree}, f_{connectivity} \in \{0.5, 1.0, 2.0\}$. The dimensionality weight was fixed at 1 throughout this search. The $3 \times 3$ combinations of the degree and connectivity factors therefore generated nine candidate weight sets for each topology. Each of the nine candidate weight sets was evaluated in three Sampling VQE runs, giving 27 calibration runs per design condition. To compare the weight sets from a common starting point, all rotation angles were set to zero at the start of every calibration run. Different random seeds were used for the optimizer and circuit sampling across the three runs. Each calibration run consisted of 150 SPSA (simultaneous perturbation stochastic approximation) optimization iterations using 8,192 shots for sampling VQE, followed by evaluation of the optimized circuit using 32,768 shots. A conditional value-at-risk (CVaR) objective with $\alpha = 0.2$ was employed throughout the Sampling VQE calculations.

For the reference topology calculations in Section IV, the penalty weight set yielding the highest mean zero-cost probability across the three calibration runs was selected. The optimized circuit parameters from the best-performing calibration run within the selected weight set were subsequently used as the initial parameters for the production calculation, which consisted of 500 SPSA iterations with 32,768 shots per circuit evaluation. The selected penalty weights and detailed calibration results are provided in Note S5. For the topology discovery calculations in Section V, the penalty weight set yielding the largest number of distinct zero-cost bitstrings across the three independent final measurements was selected. The production calculations were performed using the selected penalty weights with all circuit rotation angles reinitialized to zero. Each production calculation consisted of 200 SPSA iterations with 8,192 shots per circuit evaluation. Zero-cost bitstrings were collected throughout the optimization, followed by an independent measurement of the final circuit using 32,768 shots. Details of the weight selection and intermediate sampling procedures are provided in Note S8.

### Quantum-Hardware Evaluation

To evaluate the reproducibility of the classically optimized QCTD circuits on quantum hardware, the final variational parameters obtained from the noiseless Sampling VQE calculations were transferred directly to IBM’s superconducting quantum processor, ibm_fez. The same logical TwoLocal circuits were reconstructed using the saved parameter ordering, bound to the optimized parameter values, and transpiled to the native hardware gate set using optimization level 3 (Figure S9). No additional parameter optimization was performed on the quantum processor. The hardware calculations therefore evaluated how faithfully the classically optimized probability distributions could be reproduced under experimental device conditions. Both the noiseless Aer simulations and quantum-hardware calculations were measured using 32,768 shots. A separate hcb experiment in which hardware measurements guided parameter optimization is described in Note S6.

## Data Availability

All data that support the findings of this work are available within the article and its Supporting Information. Code for the QCTD project is available at https://github.com/shinyoung3/QCTD.

## Acknowledgements

We thank the National Research Foundation of Korea (Project Number RS-2024-00337004, RS-2024-00451160) for the financial support.

## Author Contributions

J.K. conceived the idea and supervised the overall project. S.K. designed the Hamiltonian model, performed classical simulations and quantum hardware calculations, and analyzed the data. All authors discussed the results and commented on the manuscript.

## Notes

The authors declare no competing financial interests.

# References

1. Furukawa, H., Kim, J., Ockwig, N. W., O’Keeffe, M. & Yaghi, O. M. Control of vertex geometry, structure dimensionality, functionality, and pore metrics in the reticular synthesis of crystalline metal–organic frameworks and polyhedra. *J. Am. Chem. Soc.* **130**, 11650–11661 (2008).

2. Zhu, N., Lennox, M. J., Düren, T. & Schmitt, W. Polymorphism of metal–organic frameworks: direct comparison of structures and theoretical $N_2$-uptake of topological pto- and tbo-isomers. *Chem. Commun.* **50**, 4207–4210 (2014).

3. Brunner, G. O. & Meier, W. M. Framework density distribution of zeolite-type tetrahedral nets. *Nature* **337**, 146–147 (1989).

4. Moghadam, P. Z. et al. Structure–mechanical stability relations of metal–organic frameworks via machine learning. *Matter* **1**, 219–234 (2019).

5. Bobbitt, N. S., Rosen, A. S. & Snurr, R. Q. Topological effects on separation of alkane isomers in metal–organic frameworks. *Fluid Phase Equilib.* **519**, 112642 (2020).

6. Jin, E. et al. Topology-templated synthesis of crystalline porous covalent organic frameworks. *Angew. Chem. Int. Ed.* **59**, 12162–12169 (2020).

7. O’Keeffe, M., Peskov, M. A., Ramsden, S. J. & Yaghi, O. M. The Reticular Chemistry Structure Resource (RCSR) database of, and symbols for, crystal nets. *Acc. Chem. Res.* **41**, 1782–1789 (2008).

8. Ramsden, S. J., Robins, V. & Hyde, S. T. Three-dimensional Euclidean nets from two-dimensional hyperbolic tilings: kaleidoscopic examples. *Acta Crystallogr. A* **65**, 81–108 (2009).

9. Fischer, W. Minimal densities of cubic sphere-packing types. *Acta Crystallogr. A* **60**, 246–249 (2004).

10. Fischer, W. Tetragonal sphere packings: minimal densities and subunits. *Acta Crystallogr. A* **61**, 435–444 (2005).

11. Sowa, H., Koch, E. & Fischer, W. Orthorhombic sphere packings. II. Bivariant lattice complexes. *Acta Crystallogr. A* **63**, 354–364 (2007).

12. Fischer, W. & Koch, E. Homogeneous sphere packings with triclinic symmetry. *Acta Crystallogr. A* **58**, 509–513 (2002).

13. Li, R.-J., Li, M., Zhou, X.-P., Li, D. & O’Keeffe, M. A highly stable MOF with a rod SBU and a tetracarboxylate linker: unusual topology and $CO_2$ adsorption behaviour under ambient conditions. *Chem. Commun.* **50**, 4047–4049 (2014).

14. Cichocka, M. O. et al. A porphyrinic zirconium metal–organic framework for oxygen reduction reaction: tailoring the spacing between active-sites through chain-based inorganic building units. *J. Am. Chem. Soc.* **142**, 15386–15395 (2020).

15. Wang, W.-Z. et al. Orthorhombic covalent organic frameworks with fmj topology as photocatalyst for hydrogen evolution. *Angew. Chem. Int. Ed.* **64**, e202418086 (2025).

16. Xie, Y. et al. Tuning the topology of three-dimensional covalent organic frameworks via steric control: from pts to unprecedented ljh. *J. Am. Chem. Soc.* **143**, 7279–7284 (2021).

17. León-Alcaide, L. et al. Meltable, glass-forming, iron zeolitic imidazolate frameworks. *J. Am. Chem. Soc.* **145**, 11258–11264 (2023).

18. Zhu, Z., Xiao, J., Zhang, M., Huang, Y. & Yuan, S. Precision pore engineering via fit-topology assembly in a Zn-porphyrin MOF for selective $C_2H_2$ capture. *Chem. Sci.* **16**, 22638–22646 (2025).

19. Mohseni, N., McMahon, P. L. & Byrnes, T. Ising machines as hardware solvers of combinatorial optimization problems. *Nat. Rev. Phys.* **4**, 363–379 (2022).

20. Sciorilli, M. et al. Towards large-scale quantum optimization solvers with few qubits. *Nat. Commun.* **16**, 476 (2025).

21. Xu, Z., Shang, W., Kim, S., Lee, E. & Luo, T. Quantum annealing-assisted lattice optimization. *npj Comput. Mater.* **11**, 4 (2025).

22. Ibarra-Hoyos, D. et al. Quantum-annealed machine learning discovers ductile, high strength and corrosion-resistant high-entropy alloy. *npj Comput. Mater.* **12**, 159 (2026).

23. Barkoutsos, P. K. et al. Quantum algorithm for alchemical optimization in material design. *Chem. Sci.* **12**, 4345–4352 (2021).

24. Genin, S. N. et al. Large-scale quantum computing emulation for accurate triplet states of Ir(III) and Pt(II) phosphorescent emitters. *J. Am. Chem. Soc.* **148**, 35239–35244 (2026).

25. Mariella, N. & Simonetto, A. A quantum algorithm for the sub-graph isomorphism problem. *ACM Trans. Quantum Comput.* **4**, 13 (2023).

26. Gupta, S. et al. Exploration of quantum computing and communication blocks with IBM Qiskit. *J. Discrete Math. Sci. Cryptogr.* **27**, 2041–2052 (2024).

27. Gao, H., Wang, J., Guo, Z. & Sun, J. Determining dimensionalities and multiplicities of crystal nets. *npj Comput. Mater.* **6**, 143 (2020).

28. Treacy, M. M. J., Rivin, I., Balkovsky, E., Randall, K. H. & Foster, M. D. Enumeration of periodic tetrahedral frameworks. II. Polynodal graphs. *Microporous Mesoporous Mater.* **74**, 121–132 (2004).

29. Anthony, M., Boros, E., Crama, Y. & Gruber, A. Quadratic reformulations of nonlinear binary optimization problems. *Math. Program.* **162**, 115–144 (2017).

30. Delgado-Friedrichs, O. & O’Keeffe, M. Identification of and symmetry computation for crystal nets. *Acta Crystallogr. A* **59**, 351–360 (2003).

31. Lee, S. et al. Computational screening of trillions of metal–organic frameworks for high-performance methane storage. *ACS Appl. Mater. Interfaces* **13**, 23647–23654 (2021).

32. Kang, S., Kim, Y. & Kim, J. Quantum computing based design of multivariate porous materials. *ACS Cent. Sci.* **11**, 1921–1932 (2025).

33. Li, M., Li, D., O’Keeffe, M. & Yaghi, O. M. Topological analysis of metal–organic frameworks with polytopic linkers and/or multiple building units and the minimal transitivity principle. *Chem. Rev.* **114**, 1343–1370 (2014).

34. Blatov, V. A. & Proserpio, D. M. Topological relations between three-periodic nets. II. Binodal nets. *Acta Crystallogr. A* **65**, 202–212 (2009).

35. Kalmutzki, M. J., Hanikel, N. & Yaghi, O. M. Secondary building units as the turning point in the development of the reticular chemistry of MOFs. *Sci. Adv.* **4**, eaat9180 (2018).

36. Wu, X. & Jiang, J. Precision-engineered metal–organic frameworks: fine-tuning reverse topological structure prediction and design. *Chem. Sci.* **15**, 16467–16479 (2024).

37. Chen, Z. et al. Applying the power of reticular chemistry to finding the missing alb-MOF platform based on the (6,12)-coordinated edge-transitive net. *J. Am. Chem. Soc.* **139**, 3265–3274 (2017).

38. Pelofske, E. Biased degenerate ground-state sampling of small Ising models with converged quantum approximate optimization algorithm. *Phys. Rev. E* **111**, 054103 (2025).

39. Clemente, G. et al. Variational quantum eigensolver for causal loop Feynman diagrams and directed acyclic graphs. *Phys. Rev. D* **108**, 096035 (2023).

40. Moll, N. et al. Quantum optimization using variational algorithms on near-term quantum devices. *Quantum Sci. Technol.* **3**, 030503 (2018).

41. Schwägerl, T., Chai, Y., Hartung, T., Jansen, K. & Kühn, S. Benchmarking variational quantum algorithms for combinatorial optimization in practice. *Quantum Mach. Intell.* **8**, 26 (2026).

42. Barkoutsos, P. K., Nannicini, G., Robert, A., Tavernelli, I. & Woerner, S. Improving variational quantum optimization using CVaR. *Quantum* **4**, 256 (2020).

43. Zhou, L., Wang, S.-T., Choi, S., Pichler, H. & Lukin, M. D. Quantum approximate optimization algorithm: performance, mechanism, and implementation on near-term devices. *Phys. Rev. X* **10**, 021067 (2020).

44. Zoubritzky, L. & Coudert, F.-X. CrystalNets.jl: identification of crystal topologies. *SciPost Chem.* **1**, 005 (2022).

45. Blatov, V. A., Shevchenko, A. P. & Proserpio, D. M. Applied topological analysis of crystal structures with the program package ToposPro. *Cryst. Growth Des.* **14**, 3576–3586 (2014).

46. Alexandrov, E. V., Shevchenko, A. P. & Blatov, V. A. Topological databases: why do we need them for design of coordination polymers? *Cryst. Growth Des.* **19**, 2604–2614 (2019).

47. Chung, Y. G. et al. Computation-ready, experimental metal–organic frameworks: a tool to enable high-throughput screening of nanoporous crystals. *Chem. Mater.* **26**, 6185–6192 (2014).

48. Li, S., Zhang, L., O’Halloran, K. P., Ma, H. & Pang, H. An unprecedented 3D POM–MOF based on (7,8)-connected twin Wells–Dawson clusters: synthesis, structure, electrocatalytic and photocatalytic properties. *Dalton Trans.* **44**, 2062–2065 (2015).

49. Wu, Y.-P. et al. Assembly of two novel $Cd_3/(Cd_3 + Cd_5)$-cluster-based metal–organic frameworks: structures, luminescence, and photocatalytic degradation of organic dyes. *Cryst. Growth Des.* **16**, 2309–2316 (2016).

50. Czégel, A. & G.-Tóth, B. A quantum constraint generation framework for binary linear programs. *EPJ Quantum Technol.* **12**, 54 (2025).

51. Abbassi, A., Dujardin, Y., Gourdin, E., Lacomme, P. & Prodhon, C. Fixed-qubit CVaR-VQE and quantum-inspired QUBO sampling for static and dynamic restricted vertex multicut in telecom resilience. *Sci. Rep.* https://doi.org/10.1038/s41598-026-70136-x (2026).

# Supplementary Information:

# Quantum Computing-Based Discovery of Crystalline Network Topologies

Shinyoung Kang, Jihan Kim*

Department of Chemical and Biomolecular Engineering, Korea Advanced Institute of Science and Technology 291 Daehak-ro, Yuseong-gu Daejeon 34141, Republic of Korea

* E-mail: jihankim@kaist.ac.kr. Phone: +82-42-350-7311 (Corresponding author)

**Table S1.** Lattice parameter relationships for the seven crystal systems. The inequality symbol ($\neq$) indicates the absence of a symmetry-imposed equality rather than a requirement that the parameters differ.

| Crystal System | Cell-length relationships | Cell-angle relationships | Independent parameters |
| --- | --- | --- | --- |
| Triclinic | $a \neq b \neq c$ | $\alpha \neq \beta \neq \gamma$ | 6 |
| Monoclinic | $a \neq b \neq c$ | $\alpha = \gamma = 90° \neq \beta$ | 4 |
| Orthorhombic | $a \neq b \neq c$ | $\alpha = \beta = \gamma = 90°$ | 3 |
| Tetragonal | $a = b \neq c$ | $\alpha = \beta = \gamma = 90°$ | 2 |
| Trigonal | $a = b \neq c$ | $\alpha = \beta = 90°, \gamma = 120°$ | 2 |
| Hexagonal | $a = b \neq c$ | $\alpha = \beta = 90°, \gamma = 120°$ | 2 |
| Cubic | $a = b = c$ | $\alpha = \beta = \gamma = 90°$ | 1 |

**Table S2.** The 230 three-dimensional crystallographic space-group types, grouped by crystal system. Each set of three columns lists the international numbers, Hermann-Mauguin symbols, and point-group types, from left to right. Symbols follow the conventional settings used in *International Tables for Crystallography*[1].

| No. | Hermann–Mauguin symbol | Point-group type | No. | Hermann–Mauguin symbol | Point-group type |
|---|---|---|---|---|---|
| **Triclinic** | | | **Tetragonal** | | |
| 1 | P1 | 1 | 116 | $P\overline{4}c2$ | $\overline{4}2m$ |
| 2 | $P\overline{1}$ | $\overline{1}$ | 117 | $P\overline{4}b2$ | $\overline{4}2m$ |
| **Monoclinic** | | | 118 | $P\overline{4}n2$ | $\overline{4}2m$ |
| 3 | P2 | 2 | 119 | $I\overline{4}m2$ | $\overline{4}2m$ |
| 4 | $P2_1$ | 2 | 120 | $I\overline{4}c2$ | $\overline{4}2m$ |
| 5 | C2 | 2 | 121 | $I\overline{4}2m$ | $\overline{4}2m$ |
| 6 | Pm | m | 122 | $I\overline{4}2d$ | $\overline{4}2m$ |
| 7 | Pc | m | 123 | P4/mmm | 4/mmm |
| 8 | Cm | m | 124 | P4/mcc | 4/mmm |
| 9 | Cc | m | 125 | P4/nbm | 4/mmm |
| 10 | P2/m | 2/m | 126 | P4/nnc | 4/mmm |
| 11 | $P2_1/m$ | 2/m | 127 | P4/mbm | 4/mmm |
| 12 | C2/m | 2/m | 128 | P4/mnc | 4/mmm |
| 13 | P2/c | 2/m | 129 | P4/nmm | 4/mmm |
| 14 | $P2_1/c$ | 2/m | 130 | P4/ncc | 4/mmm |
| 15 | C2/c | 2/m | 131 | $P4_2/mmc$ | 4/mmm |
| **Orthorhombic** | | | 132 | $P4_2/mcm$ | 4/mmm |
| 16 | P222 | 222 | 133 | $P4_2/nbc$ | 4/mmm |
| 17 | $P222_1$ | 222 | 134 | $P4_2/nnm$ | 4/mmm |
| 18 | $P2_12_12$ | 222 | 135 | $P4_2/mbc$ | 4/mmm |
| 19 | $P2_12_12_1$ | 222 | 136 | $P4_2/mnm$ | 4/mmm |
| 20 | $C222_1$ | 222 | 137 | $P4_2/nmc$ | 4/mmm |
| 21 | C222 | 222 | 138 | $P4_2/ncm$ | 4/mmm |
| 22 | F222 | 222 | 139 | I4/mmm | 4/mmm |
| 23 | I222 | 222 | 140 | I4/mcm | 4/mmm |
| 24 | $I2_12_12_1$ | 222 | 141 | $I4_1/amd$ | 4/mmm |
| 25 | Pmm2 | mm2 | 142 | $I4_1/acd$ | 4/mmm |
| 26 | $Pmc2_1$ | mm2 | **Trigonal** | | |
| 27 | Pcc2 | mm2 | 143 | P3 | 3 |
| 28 | Pma2 | mm2 | 144 | $P3_1$ | 3 |
| 29 | $Pca2_1$ | mm2 | 145 | $P3_2$ | 3 |
| 30 | Pnc2 | mm2 | 146 | R3 | 3 |
| 31 | $Pmn2_1$ | mm2 | 147 | $P\overline{3}$ | $\overline{3}$ |
| 32 | Pba2 | mm2 | 148 | $R\overline{3}$ | $\overline{3}$ |
| 33 | $Pna2_1$ | mm2 | 149 | P312 | 32 |
| 34 | Pnn2 | mm2 | 150 | P321 | 32 |
| 35 | Cmm2 | mm2 | 151 | $P3_112$ | 32 |
| 36 | $Cmc2_1$ | mm2 | 152 | $P3_121$ | 32 |
| 37 | Ccc2 | mm2 | 153 | $P3_212$ | 32 |
| 38 | Amm2 | mm2 | 154 | $P3_221$ | 32 |

| No. | Hermann–Mauguin symbol | Point-group type | No. | Hermann–Mauguin symbol | Point-group type |
|---|---|---|---|---|---|
| 39 | Aem2 | mm2 | 155 | R32 | 32 |
| 40 | Ama2 | mm2 | 156 | P3m1 | 3m |
| 41 | Aea2 | mm2 | 157 | P31m | 3m |
| 42 | Fmm2 | mm2 | 158 | P3c1 | 3m |
| 43 | Fdd2 | mm2 | 159 | P31c | 3m |
| 44 | Imm2 | mm2 | 160 | R3m | 3m |
| 45 | Iba2 | mm2 | 161 | R3c | 3m |
| 46 | Ima2 | mm2 | 162 | $P\overline{3}1m$ | $\overline{3}m$ |
| 47 | Pmmm | mmm | 163 | $P\overline{3}1c$ | $\overline{3}m$ |
| 48 | Pnnn | mmm | 164 | $P\overline{3}m1$ | $\overline{3}m$ |
| 49 | Pccm | mmm | 165 | $P\overline{3}c1$ | $\overline{3}m$ |
| 50 | Pban | mmm | 166 | $R\overline{3}m$ | $\overline{3}m$ |
| 51 | Pmma | mmm | 167 | $R\overline{3}c$ | $\overline{3}m$ |
| 52 | Pnna | mmm | **Hexagonal** | | |
| 53 | Pmna | mmm | 168 | P6 | 6 |
| 54 | Pcca | mmm | 169 | $P6_1$ | 6 |
| 55 | Pbam | mmm | 170 | $P6_5$ | 6 |
| 56 | Pccn | mmm | 171 | $P6_2$ | 6 |
| 57 | Pbcm | mmm | 172 | $P6_4$ | 6 |
| 58 | Pnnm | mmm | 173 | $P6_3$ | 6 |
| 59 | Pmmn | mmm | 174 | $P\overline{6}$ | $\overline{6}$ |
| 60 | Pbcn | mmm | 175 | P6/m | 6/m |
| 61 | Pbca | mmm | 176 | $P6_3/m$ | 6/m |
| 62 | Pnma | mmm | 177 | P622 | 622 |
| 63 | Cmcm | mmm | 178 | $P6_122$ | 622 |
| 64 | Cmce | mmm | 179 | $P6_522$ | 622 |
| 65 | Cmmm | mmm | 180 | $P6_222$ | 622 |
| 66 | Cccm | mmm | 181 | $P6_422$ | 622 |
| 67 | Cmme | mmm | 182 | $P6_322$ | 622 |
| 68 | Ccce | mmm | 183 | P6mm | 6mm |
| 69 | Fmmm | mmm | 184 | P6cc | 6mm |
| 70 | Fddd | mmm | 185 | $P6_3cm$ | 6mm |
| 71 | Immm | mmm | 186 | $P6_3mc$ | 6mm |
| 72 | Ibam | mmm | 187 | $P\overline{6}m2$ | $\overline{6}m2$ |
| 73 | Ibca | mmm | 188 | $P\overline{6}c2$ | $\overline{6}m2$ |
| 74 | Imma | mmm | 189 | $P\overline{6}2m$ | $\overline{6}m2$ |
| **Tetragonal** | | | 190 | $P\overline{6}2c$ | $\overline{6}m2$ |
| 75 | P4 | 4 | 191 | P6/mmm | 6/mmm |
| 76 | $P4_1$ | 4 | 192 | P6/mcc | 6/mmm |
| 77 | $P4_2$ | 4 | 193 | $P6_3/mcm$ | 6/mmm |
| 78 | $P4_3$ | 4 | 194 | $P6_3/mmc$ | 6/mmm |
| 79 | I4 | 4 | **Cubic** | | |
| 80 | $I4_1$ | 4 | 195 | P23 | 23 |
| 81 | $P\overline{4}$ | $\overline{4}$ | 196 | F23 | 23 |

| No. | Hermann–Mauguin symbol | Point-group type | No. | Hermann–Mauguin symbol | Point-group type |
|---|---|---|---|---|---|
| 82 | $I\overline{4}$ | $\overline{4}$ | 197 | $I23$ | $23$ |
| 83 | $P4/m$ | $4/m$ | 198 | $P2_13$ | $23$ |
| 84 | $P4_2/m$ | $4/m$ | 199 | $I2_13$ | $23$ |
| 85 | $P4/n$ | $4/m$ | 200 | $Pm\overline{3}$ | $m\overline{3}$ |
| 86 | $P4_2/n$ | $4/m$ | 201 | $Pn\overline{3}$ | $m\overline{3}$ |
| 87 | $I4/m$ | $4/m$ | 202 | $Fm\overline{3}$ | $m\overline{3}$ |
| 88 | $I4_1/a$ | $4/m$ | 203 | $Fd\overline{3}$ | $m\overline{3}$ |
| 89 | $P422$ | $422$ | 204 | $Im\overline{3}$ | $m\overline{3}$ |
| 90 | $P42_12$ | $422$ | 205 | $Pa\overline{3}$ | $m\overline{3}$ |
| 91 | $P4_122$ | $422$ | 206 | $Ia\overline{3}$ | $m\overline{3}$ |
| 92 | $P4_12_12$ | $422$ | 207 | $P432$ | $432$ |
| 93 | $P4_222$ | $422$ | 208 | $P4_232$ | $432$ |
| 94 | $P4_22_12$ | $422$ | 209 | $F432$ | $432$ |
| 95 | $P4_322$ | $422$ | 210 | $F4_132$ | $432$ |
| 96 | $P4_32_12$ | $422$ | 211 | $I432$ | $432$ |
| 97 | $I422$ | $422$ | 212 | $P4_332$ | $432$ |
| 98 | $I4_122$ | $422$ | 213 | $P4_132$ | $432$ |
| 99 | $P4mm$ | $4mm$ | 214 | $I4_132$ | $432$ |
| 100 | $P4bm$ | $4mm$ | 215 | $P\overline{4}3m$ | $\overline{4}3m$ |
| 101 | $P4_2cm$ | $4mm$ | 216 | $F\overline{4}3m$ | $\overline{4}3m$ |
| 102 | $P4_2nm$ | $4mm$ | 217 | $I\overline{4}3m$ | $\overline{4}3m$ |
| 103 | $P4cc$ | $4mm$ | 218 | $P\overline{4}3n$ | $\overline{4}3m$ |
| 104 | $P4nc$ | $4mm$ | 219 | $F\overline{4}3c$ | $\overline{4}3m$ |
| 105 | $P4_2mc$ | $4mm$ | 220 | $I\overline{4}3d$ | $\overline{4}3m$ |
| 106 | $P4_2bc$ | $4mm$ | 221 | $Pm\overline{3}m$ | $m\overline{3}m$ |
| 107 | $I4mm$ | $4mm$ | 222 | $Pn\overline{3}n$ | $m\overline{3}m$ |
| 108 | $I4cm$ | $4mm$ | 223 | $Pm\overline{3}n$ | $m\overline{3}m$ |
| 109 | $I4_1md$ | $4mm$ | 224 | $Pn\overline{3}m$ | $m\overline{3}m$ |
| 110 | $I4_1cd$ | $4mm$ | 225 | $Fm\overline{3}m$ | $m\overline{3}m$ |
| 111 | $P\overline{4}2m$ | $\overline{4}2m$ | 226 | $Fm\overline{3}c$ | $m\overline{3}m$ |
| 112 | $P\overline{4}2c$ | $\overline{4}2m$ | 227 | $Fd\overline{3}m$ | $m\overline{3}m$ |
| 113 | $P\overline{4}2_1m$ | $\overline{4}2m$ | 228 | $Fd\overline{3}c$ | $m\overline{3}m$ |
| 114 | $P\overline{4}2_1c$ | $\overline{4}2m$ | 229 | $Im\overline{3}m$ | $m\overline{3}m$ |
| 115 | $P\overline{4}m2$ | $\overline{4}2m$ | 230 | $Ia\overline{3}d$ | $m\overline{3}m$ |

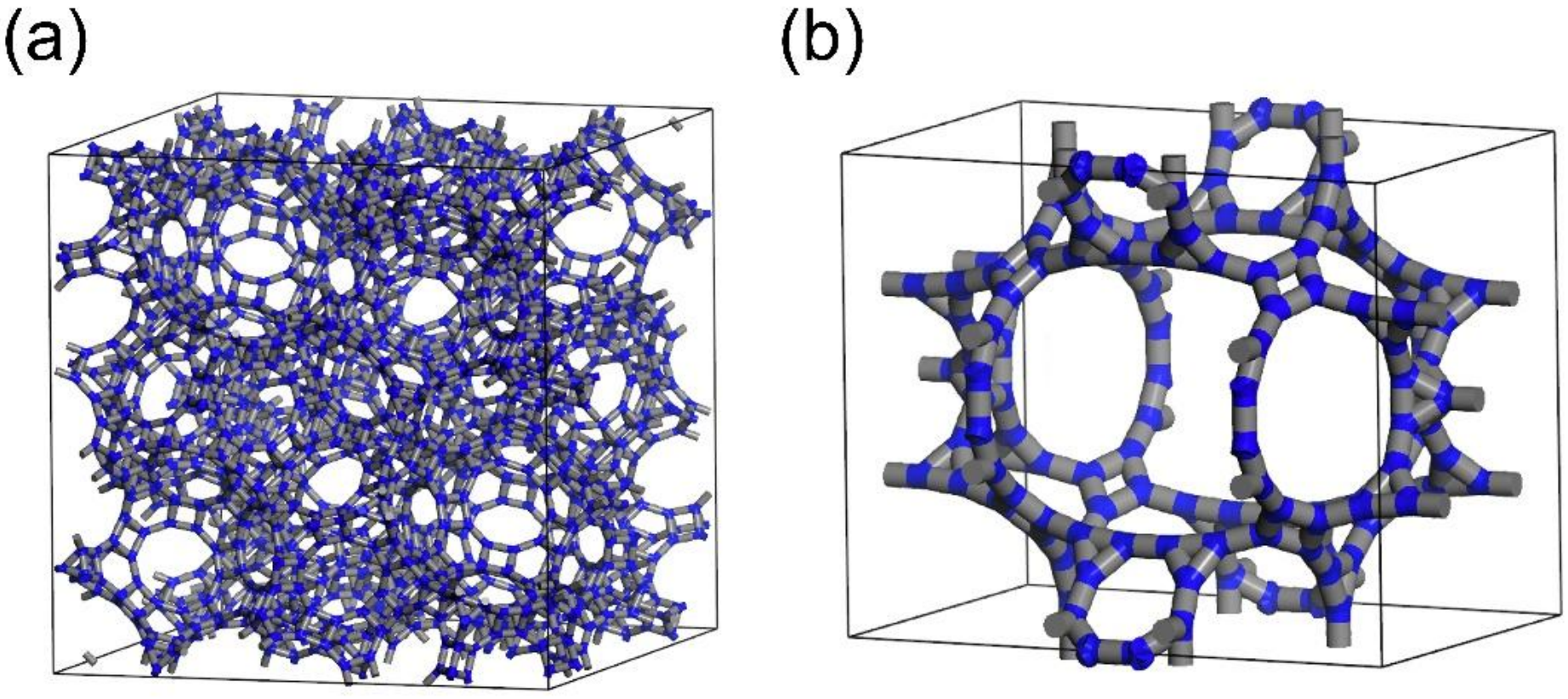

**Figure S1.** Representative topologies illustrating the disparity in reported topological complexity: **(a)** the cubic mtn-e-a topology and **(b)** orthorhombic tim-a topology. Nodes and edges are shown in blue and gray, respectively.

## Note S1. Translation windows for periodic-edge enumeration

QCTD constructs candidate periodic edges by considering connections between nodes in a reference unit cell and nodes in a finite set of translated cells. This set defines the predefined translation window, $\mathcal{M}_d$, where $d$ denotes the target periodic dimensionality. In the default implementation, each component of the integer lattice-translation vector takes one of three values, $-1$, $0$, or $1$:

$$\mathcal{M}_d = \{\mathrm{T} = (t_1, \ldots, t_d) \mid t_\mu \in \{-1, 0, 1\}\} \qquad (1)$$

The number of translations included in this window is therefore

$$M = |\mathcal{M}_d| = 3^d \qquad (2)$$

In 2D, $\mathcal{M}_2$ contains nine translations labeled $T_0, \ldots, T_8$, with $T_0 = (0, 0)$. In 3D, $\mathcal{M}_3$ contains 27 translations labeled $T_0, \ldots, T_{26}$, with $T_0 = (0, 0, 0)$. Here, $T_n$ identifies a full translation vector, whereas $t_\mu$ denotes a coordinate component. The complete label-vector correspondence and its visualization are provided in Table S3 and Figure S2, respectively.

**Table S3.** Indexed translation vectors for the default 2D and 3D windows. The 2D labels follow Figure 1e and the 3D labels use the same in-plane order within each layer.

| 2D translations | | 3D translations<br>Lower layer | | 3D translations<br>Central layer | | 3D translations<br>Upper layer | |
|---|---|---|---|---|---|---|---|
| **Label** | **Vector** | **Label** | **Vector** | **Label** | **Vector** | **Label** | **Vector** |
| $T_0$ | (0,0) | $T_9$ | (0,0,-1) | $T_0$ | (0,0,0) | $T_{18}$ | (0,0,1) |
| $T_1$ | (1,0) | $T_{10}$ | (1,0,-1) | $T_1$ | (1,0,0) | $T_{19}$ | (1,0,1) |
| $T_2$ | (0,1) | $T_{11}$ | (0,1,-1) | $T_2$ | (0,1,0) | $T_{20}$ | (0,1,1) |
| $T_3$ | (1,1) | $T_{12}$ | (1,1,-1) | $T_3$ | (1,1,0) | $T_{21}$ | (1,1,1) |
| $T_4$ | (1,-1) | $T_{13}$ | (1,-1,-1) | $T_4$ | (1,-1,0) | $T_{22}$ | (1,-1,1) |
| $T_5$ | (-1,0) | $T_{14}$ | (-1,0,-1) | $T_5$ | (-1,0,0) | $T_{23}$ | (-1,0,1) |
| $T_6$ | (0,-1) | $T_{15}$ | (0,-1,-1) | $T_6$ | (0,-1,0) | $T_{24}$ | (0,-1,1) |
| $T_7$ | (-1,-1) | $T_{16}$ | (-1,-1,-1) | $T_7$ | (-1,-1,0) | $T_{25}$ | (-1,-1,1) |
| $T_8$ | (-1,1) | $T_{17}$ | (-1,1,-1) | $T_8$ | (-1,1,0) | $T_{26}$ | (-1,1,1) |

These vectors are defined relative to the crystallographic lattice basis. For example, $\mathrm{T} = (1, -1, 0)$ represents the Cartesian translation $a - b$. Consequently, the window specifies a range of cell indices rather than a fixed Cartesian distance or a nearest-neighbor cutoff. For nonorthogonal lattices, the same index window forms an arrangement of parallelogram or parallelepiped cells.

For each pair of distinct nodes, $i < j$, QCTD generates the inter-node edges $e(i, j, \mathrm{T})$ for all $\mathrm{T} \in \mathcal{M}_d$. Periodic self-edges $e(i, i, \mathrm{T})$ are also included for nonzero translations. Because the graph is undirected, an edge and its reversed periodic representation are equivalent as $e(i, j, \mathrm{T}) \equiv e(j, i, -\mathrm{T})$. Thus, only one representative from each pair of opposite translations is required for self-edges, giving four self-edge candidates per node in 2D and 13 in 3D. The total number of distinct seed edges is

$$N_{\mathrm{seed}} = M\binom{N_{\mathrm{node}}}{2} + N_{\mathrm{node}}\frac{M - 1}{2} = \frac{M{N_{\mathrm{node}}}^2 - N_{\mathrm{node}}}{2} \qquad (3)$$

For the hcb example, $N_{\mathrm{node}} = 2$ and $M = 9$, yielding nine inter-node edges and eight periodic self-edges, or 17 seed edges in total. The translation window limits only the initial seed-edge enumeration (Table S5). Subsequent application of the space-group symmetry operations can generate orbit members outside this window (Table S5), which are retained to preserve complete symmetry orbits, as described in Note S2. The finite window therefore does not represent a physical boundary of the resulting periodic topology.

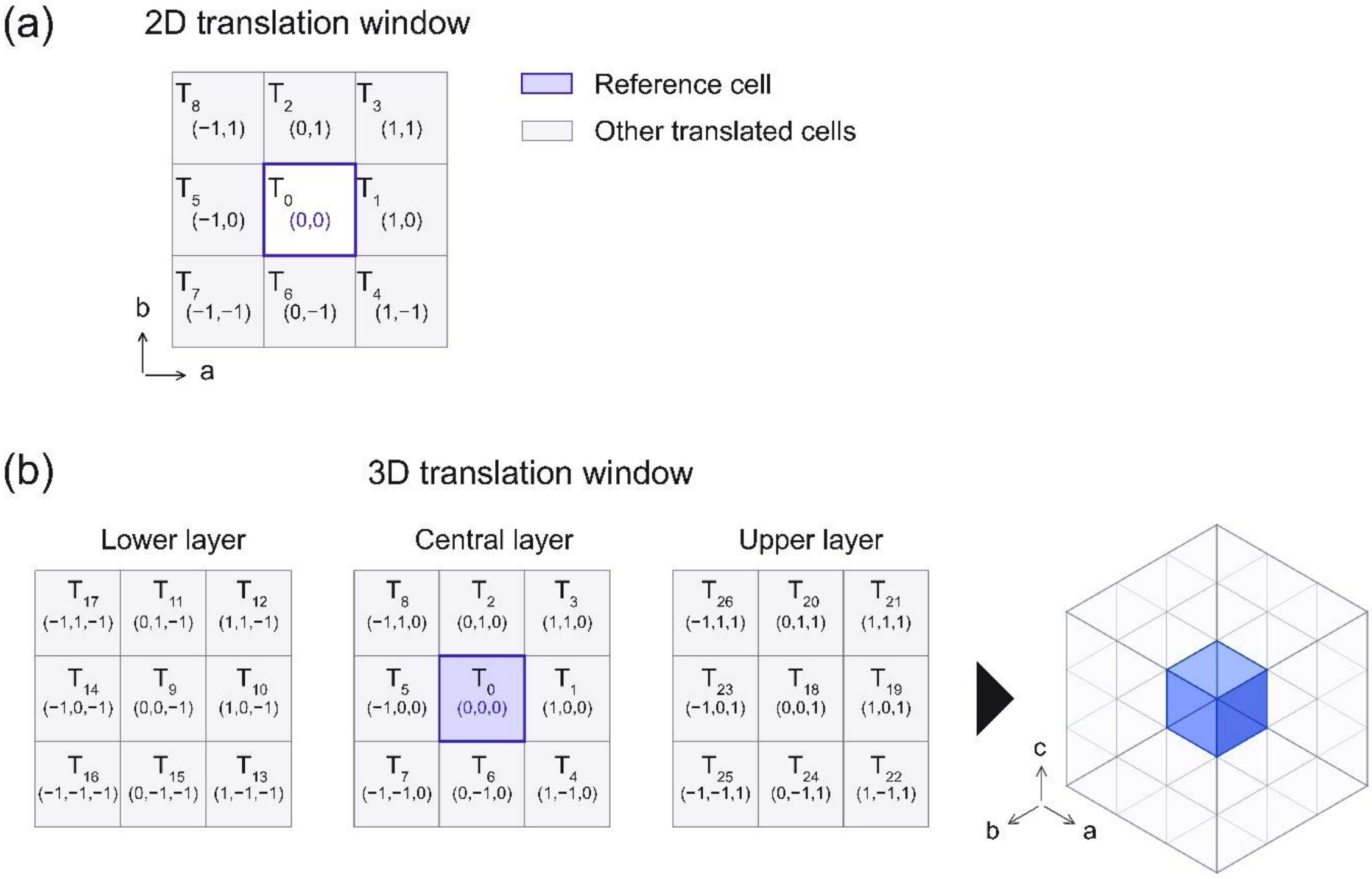

**Figure S2.** Default translation windows used for periodic-edge enumeration in QCTD. **(a)** The two-dimensional window contains nine translations. **(b)** The three-dimensional window contains 27 translations shown as lower, central, and upper $3 \times 3$ layers. The reference cell $T_0$ is highlighted in blue in each dimensionality. Labels identify complete integer lattice-translation vectors in the crystallographic basis.

**Table S4.** The 12 unique in-plane symmetry operations, $G_{191}^{2\mathrm{D}}$, obtained by projecting the three-dimensional *P6/mmm* (space-group No. 191) symmetry operations onto the two-dimensional hexagonal lattice. Transformations are expressed in fractional coordinates.

| Operation | Coordinate transformation |
| --- | --- |
| $g_1$ | $(x, y) \rightarrow (x, y)$ |
| $g_2$ | $(x, y) \rightarrow (-y, x - y)$ |
| $g_3$ | $(x, y) \rightarrow (-x + y, -x)$ |
| $g_4$ | $(x, y) \rightarrow (-x, -y)$ |
| $g_5$ | $(x, y) \rightarrow (y, -x + y)$ |
| $g_6$ | $(x, y) \rightarrow (x - y, x)$ |
| $g_7$ | $(x, y) \rightarrow (y, x)$ |
| $g_8$ | $(x, y) \rightarrow (x - y, -y)$ |
| $g_9$ | $(x, y) \rightarrow (-x, -x + y)$ |
| $g_{10}$ | $(x, y) \rightarrow (-y, -x)$ |
| $g_{11}$ | $(x, y) \rightarrow (-x + y, y)$ |
| $g_{12}$ | $(x, y) \rightarrow (x, x - y)$ |

Application of the symmetry operations can map an in-window seed edge to an equivalent edge whose translation vector lies outside this window. These additional symmetry-generated edges are retained as members of the corresponding orbit without introducing additional qubits. Consequently, the 17 in-window seed edges expand to 27 symmetry-complete edge members while remaining represented by the same six orbit qubits (Table S5).

**Table S5.** Symmetry classification of the node connectivity for the hcb topology under *P6/mmm* symmetry. The 17 in-window seed edges are highlighted in bold.

| **Orbit,** $O_k$ | **Edge,** $e_n = (i, j, T_n)$ | **Orbit,** $O_k$ | **Edge,** $e_n = (i, j, T_n)$ |
|---|---|---|---|
| $O_0$ | $(\mathbf{0}, \mathbf{1}, (\mathbf{0}, \mathbf{0}))$ | $O_4$ | $(\mathbf{0}, \mathbf{0}, (\mathbf{1}, \mathbf{0}))$ |
| | $(\mathbf{0}, \mathbf{1}, (\mathbf{0}, \mathbf{1}))$ | | $(\mathbf{0}, \mathbf{0}, (\mathbf{0}, \mathbf{1}))$ |
| | $(\mathbf{0}, \mathbf{1}, (\mathbf{-1}, \mathbf{0}))$ | | $(\mathbf{0}, \mathbf{0}, (\mathbf{1}, \mathbf{1}))$ |
| $O_1$ | $(\mathbf{0}, \mathbf{1}, (\mathbf{1}, \mathbf{0}))$ | | $(\mathbf{1}, \mathbf{1}, (\mathbf{1}, \mathbf{0}))$ |
| | $(\mathbf{0}, \mathbf{1}, (\mathbf{0}, \mathbf{-1}))$ | | $(\mathbf{1}, \mathbf{1}, (\mathbf{0}, \mathbf{1}))$ |
| | $(0, 1, (-2, -1))$ | | $(\mathbf{1}, \mathbf{1}, (\mathbf{1}, \mathbf{1}))$ |
| | $(0, 1, (-2, 0))$ | $O_5$ | $(\mathbf{0}, \mathbf{0}, (\mathbf{1}, \mathbf{-1}))$ |
| | $(0, 1, (0, 2))$ | | $(\mathbf{1}, \mathbf{1}, (\mathbf{1}, \mathbf{-1}))$ |
| | $(0, 1, (1, 2))$ | | $(0, 0, (1, 2))$ |
| $O_2$ | $(\mathbf{0}, \mathbf{1}, (\mathbf{1}, \mathbf{1}))$ | | $(0, 0, (2, 1))$ |
| | $(\mathbf{0}, \mathbf{1}, (\mathbf{-1}, \mathbf{-1}))$ | | $(1, 1, (1, 2))$ |
| | $(\mathbf{0}, \mathbf{1}, (\mathbf{-1}, \mathbf{1}))$ | | $(1, 1, (2, 1))$ |
| $O_3$ | $(\mathbf{0}, \mathbf{1}, (\mathbf{1}, \mathbf{-1}))$ | | |
| | $(0, 1, (-3, -1))$ | | |
| | $(0, 1, (1, 3))$ | | |

## Note S2. Construction of symmetry-complete periodic edge orbits

The edge orbits are constructed by applying the prescribed crystallographic symmetry operations to the seed edges generated within the translation window, $\mathcal{M}_d$ (Note S1). Symmetry-compatible reference coordinates are assigned according to the selected Wyckoff positions to determine how node indices and lattice-translation vectors transform. These reference coordinates only establish the symmetry mapping and their optimized lattice parameters are obtained during classical reconstruction. A crystallographic symmetry operation acts on a fractional coordinate vector, $\mathrm{r}$, as

$$g(\mathrm{r}) = R_g\mathrm{r} + \tau_g \quad (4)$$

where $R_g$ is the matrix representing the linear part of the operation and $\tau_g$ is its translational part. Under this operation, each reference node maps to a periodic image of a symmetry-equivalent node:

$$R_g\mathrm{r}_i + \tau_g = \mathrm{r}_{i'} + \mathrm{L}_i$$

$$R_g\mathrm{r}_j + \tau_g = \mathrm{r}_{j'} + \mathrm{L}_j \quad (5)$$

where $i'$ and $j'$ are the transformed node indices, and $\mathrm{L}_i, \mathrm{L}_j \in \mathbb{Z}^d$ identify the translated cells containing the transformed nodes.

For a periodic edge $e(i, j, \mathrm{T})$, the original endpoints are $\mathrm{r}_i$ and $\mathrm{r}_j + \mathrm{T}$. After applying $g$, both endpoints are translated by $-\mathrm{L}_i$ to return the first endpoint to its reference-cell position. The transformed edge is therefore

$$g(e(i, j, \mathrm{T})) = e(i', j', \mathrm{T}')$$

$$\mathrm{T}' = R_g\mathrm{T} + \mathrm{L}_j - \mathrm{L}_i \quad (6)$$

Thus, transforming the edge requires both the matrix-transformed vector, $R_g\mathrm{T}$, and the difference between the node-specific lattice shifts. Applying $R_g$ to $\mathrm{T}$ alone generally does not give the correct periodic edge.

Because the graph is undirected, $e(i, j, \mathrm{T}) \equiv e(j, i, -\mathrm{T})$, each transformed edge is converted to a unique representation before duplicate members are removed. Inter-node edges are written with $i < j$, reversing the sign of $\mathrm{T}$ when the node order is exchanged. For periodic self-edges, one representative of the pair $\mathrm{T}$ and $-\mathrm{T}$ is retained, with the first nonzero component chosen to be positive. For the hcb example, the two reference nodes occupy the projected $2\mathrm{c}$ Wyckoff positions of $\mathrm{P6/mmm}$

$$\mathrm{r}_0 = (\frac{1}{3}, \frac{2}{3}), \quad \mathrm{r}_1 = (\frac{2}{3}, \frac{1}{3}) \quad (7)$$

Consider the seed edge $e(0, 1, (1, 0))$ and the operation $g_3(x, y) = (-x + y, -x)$, listed in Table S4. This operation gives

$$g_3(\mathrm{r}_0) = (\frac{1}{3}, -\frac{1}{3}) = \mathrm{r}_0 + (0, -1),$$

$$g_3(\mathrm{r}_1) = (-\frac{1}{3}, -\frac{2}{3}) = \mathrm{r}_1 + (-1, -1). \quad (8)$$

Hence, $\mathrm{L}_0 = (0,-1)$, $\mathrm{L}_1 = (-1,-1)$, and $R_{g_3}(1,0) = (-1,-1)$. The transformed translation vector is

$$
\begin{gathered}
\mathrm{T}' = R_{g_3}\mathrm{T} + \mathrm{L}_1 - \mathrm{L}_0 \\
= (-1,-1) + (-1,-1) - (0,-1) \\
= (-2,-1). \quad (9)
\end{gathered}
$$

Therefore,

$$
g_3(e(0,1,(1,0))) = e(0,1,(-2,-1)) \qquad (10)
$$

Although $(-2,-1)$ lies outside the initial window, $M_2 = \{-1,0,1\}^2$, this edge must be retained because it is symmetry-equivalent to the original seed. Applying all 12 operations in ${G_{191}}^{\mathrm{2D}}$ and removing duplicate representations produces

$$
\begin{gathered}
\mathrm{O}_1 = \{e(0,1,(1,0)), e(0,1,(0,-1)), e(0,1,(-2,-1)), e(0,1,(-2,0)), \\
e(0,1,(0,2)), e(0,1,(1,2))\} \qquad (11)
\end{gathered}
$$

Only the first two members belong to the initial translation window and the remaining four are generated by symmetry. All six members are represented collectively by the same orbit qubit, $q_1$. Finally, applying the edge-transformation and duplicate-removal procedure described above to the in-window seed edges yields the symmetry-complete periodic edge orbits listed in Table S5.

# Note S3. Dimensionality and connectivity constraints and their auxiliary-qubit requirements

## Dimensionality constraint

The dimensionality constraint is constructed from the nonzero lattice-translation vectors of the symmetry-complete edge orbits, including symmetry-generated members outside the initial translation window (Note S2). Let $\mathrm{D}_d$ denote the set of orbit indices $k$ satisfying the edge-translation rank criterion, $R_k \geq d$, as defined in the main text, and let $m_d = |\mathrm{D}_d|$. For a given orbit assignment, the number of selected orbits with indices in $\mathrm{D}_d$ is $n_d = \sum_{k \in \mathrm{D}_d} q_k$. The requirement $n_d \geq 1$ is expressed using a nonnegative integer slack variable:

$$n_d - 1 = s_{\mathrm{dim}}, \quad s_{\mathrm{dim}} = \sum_{\beta=0}^{B_{\mathrm{dim}}-1} 2^{\beta} y_{\beta}^{\mathrm{dim}}, \quad y_{\beta}^{\mathrm{dim}} \in \{0,1\} \quad (12\mathrm{a})$$

Because at most $m_d$ orbits belonging to $\mathrm{D}_d$ can be selected, the slack variable must represent integers from 0 to $m_d - 1$. The required number of binary auxiliary variables is therefore

$$B_{\mathrm{dim}} = \lceil \log_2 m_d \rceil, \quad m_d \geq 1. \quad (12\mathrm{b})$$

Thus, the slack-qubit requirement increases logarithmically with the number of orbits satisfying the target rank criterion. When $m_d = 1$, no slack qubit is required and the constraint directly requires selection of the sole orbit in $\mathrm{D}_d$. For the hcb example, all six edge orbits satisfy $R_k = 2$, giving $m_2 = 6$ and $B_{\mathrm{dim}} = 3$. Accordingly, the dimension cost term in equation 7 of the main text can be explicitly written as , $H_{dimension}^{hcb} = (q_0 + q_1 + q_2 + q_3 + q_4 + q_5 - y_0^{dim} - 2y_1^{dim} - 4y_2^{dim} - 1)^2$. The three auxiliary qubits represent the number of selected orbits beyond the required minimum of one, allowing all possible selections of one to six edge orbits to satisfy the dimensionality constraint. For example, when $q_0 = 1$ and all other orbit qubits are zero, the dimension cost vanishes for $y_0^{dim} = y_1^{dim} = y_2^{dim} = 0$. For hcb, this single-orbit formulation is sufficient to impose the edge-translation rank criterion, so no orbit-pair variables are introduced.

Meanwhile, the target translation rank may also be obtained by combining orbits whose individual ranks are insufficient. The single-orbit formulation can therefore be extended to include orbit-pair terms, allowing such combinations to satisfy the dimensionality constraint. This extension is optional and requires additional auxiliary qubits to represent the simultaneous selection of two orbits. Such combinations become particularly relevant as crystal symmetry decreases, because individual orbits may span only a subset of the required lattice directions. When this extension is used, let $\mathrm{V}_k$ denote the set of nonzero translation vectors belonging to orbit $O_k$. The set of qualifying orbit pairs is defined as

$$\mathrm{P}_d = \{(k,\ell) \mid 0 \leq k < \ell < N_{\mathrm{orbit}}, \ \mathrm{rank}(\mathrm{V}_k \cup \mathrm{V}_\ell) \geq d\} \quad (12\mathrm{c})$$

For example, two rank-1 orbits with translation vectors along independent directions jointly satisfy the edge-translation rank criterion for a two-dimensional target. Each qualifying pair is represented by an additional binary variable $z_{k\ell}$, which indicates whether both constituent orbits are selected:

$$z_{k\ell} = q_k q_\ell. \quad (12\mathrm{d})$$

Direct substitution of this product into the squared dimensionality constraint can introduce terms of higher than quadratic order. To retain a quadratic Hamiltonian, the product relation is instead enforced by the penalty

$$P_{k\ell} = q_k q_\ell - 2q_k z_{k\ell} - 2q_\ell z_{k\ell} + 3z_{k\ell}. \quad (12e)$$

For binary variables, $P_{k\ell}$ is nonnegative and equals zero if and only if when $z_{k\ell} = q_k q_\ell$. The weighted dimensionality penalty incorporating both individual orbits and orbit pairs can therefore be written as

$$H_{\text{dimension}}^{\text{extended}} = \lambda_{\text{dim}} \Big( \sum_{k \in \mathrm{D}_d} q_k + \sum_{(k,\ell) \in \mathrm{P}_d} z_{k\ell} - 1 - \sum_{\beta=0}^{B_{\text{dim}}-1} 2^\beta y_\beta^{\text{dim}} \Big)^2$$

$$+ \lambda_{\text{aux}} \sum_{(k,\ell) \in \mathrm{P}_d} P_{k\ell} \quad (12f)$$

where $\lambda_{\text{dim}}$ and $\lambda_{\text{aux}}$ are positive penalty weights. A zero value requires selection of at least one orbit belonging to $\mathrm{D}_d$, or simultaneous selection of both orbits in a pair belonging to $\mathrm{P}_d$, together with consistent assignments of the product and slack variables.

Let $K_d = m_d + |\mathrm{P}_d|$ denote the total number of individual-orbit and orbit-pair terms included in the dimensionality constraint. For $K_d \geq 1$, the corresponding auxiliary-qubit requirement is

$$B_{\text{dim}} = \lceil \log_2 K_d \rceil, \quad N_{\text{aux}}^{\text{dim}} = |\mathrm{P}_d| + B_{\text{dim}}. \quad (12g)$$

The first contribution counts the product variables associated with orbit pairs, and the second counts the binary slack variables. When the single-orbit formulation is used, $\mathrm{P}_d = 0$, so $\mathrm{K}_d = m_d$ and the auxiliary-qubit requirement reduces to $N_{\text{aux}}^{\text{dim}} = B_{\text{dim}} = [\log_2 m_d]$, consistent with equation (12b). For hcb, this gives three dimensionality slack qubits without introducing orbit-pair product variables. At most $\frac{N_{\text{orbit}}(N_{\text{orbit}} - 1)}{2}$ pair variables can be introduced. Thus, including all qualifying pairs can produce a quadratic increase in the product-qubit requirement, whereas the slack-qubit requirement remains logarithmic in the total number of included terms. The same dimensionality construction applies to both the Full and Reduced Hamiltonians.

## Connectivity constraint in the Full Hamiltonian

In the Full Hamiltonian, the connectivity constraint is imposed independently for every unique partition of the crystallographic nodes into two non-empty groups. Since the partitions $S \mid \overline{S}$ and $\overline{S} \mid S$ are equivalent, the total number of unique node partitions is given by

$$N_{\text{partition}} = 2^{N_{\text{node}}-1} - 1. \quad (13a)$$

For each partition $S \mid \overline{S}$, the crossing coefficient $A_{S,k}$ of orbit $O_k$ is defined as

$$A_{S,k} = \begin{cases} 1, & \text{if } O_k \text{ contains an edge crossing } S \mid \overline{S}, \\ 0, & \text{otherwise.} \end{cases} \quad (13b)$$

The crossing coefficient $A_{S,k}$ is binary irrespective of the number of individual edges in $O_k$ that cross the corresponding partition. The connectivity constraint requires the selection of at least one crossing orbit for every partition.

Let $m_S$ denote the total number of candidate edge orbits crossing partition $S \mid \overline{S}$ and $n_S$ the number of selected crossing orbits, such that

$$m_S = \sum_{k=0}^{N_{\mathrm{orbit}}-1} A_{S,k}\,, \qquad n_S = \sum_{k=0}^{N_{\mathrm{orbit}}-1} A_{S,k}\, q_k. \quad (13\mathrm{c})$$

As in the dimensionality constraint, the inequality $n_S \geq 1$ is converted into an equality by introducing a non-negative integer slack variable, $s_S^{\mathrm{conn}}$, which represents the number of selected crossing orbits beyond the required minimum of one.

$$n_S - 1 = s_S^{\mathrm{conn}}, \quad s_S^{\mathrm{conn}} = \sum_{\beta=0}^{B_{\mathrm{conn},S}-1} 2^{\beta}\, y_{S,\beta}^{\mathrm{conn}}, \quad y_{S,\beta}^{\mathrm{conn}} \in \{0,1\}. \quad (13\mathrm{d})$$

Since the maximum number of selected crossing orbits is $m_S$, the slack variable must represent integers ranging from 0 to $m_S - 1$. The minimum number of auxiliary qubits required for the corresponding partition is therefore

$$B_{\mathrm{conn},S} = \lceil \log_2 m_S \rceil, \qquad m_S \geq 1. \quad (13\mathrm{e})$$

When $m_S = 1$, the corresponding orbit must be selected and no connectivity auxiliary qubit is required for that partition. If $m_S = 0$, the candidate edge set cannot satisfy the connectivity requirement for the prescribed node partition.

Because the connectivity constraint must be satisfied independently for each partition, the total number of connectivity auxiliary qubits in the Full Hamiltonian, using the minimum binary representation for each partition, is given by

$$N_{\mathrm{aux}}^{\mathrm{conn,full}} = \sum_{S \in \mathcal{C}} B_{\mathrm{conn},S}\,, \quad (13\mathrm{f})$$

where $\mathcal{C}$ denotes the set of unique node partitions. Although the number of auxiliary qubits associated with an individual partition increases logarithmically with $m_S$, the number of distinct partitions increases exponentially with $N_{\mathrm{node}}$. Consequently, the connectivity auxiliary qubits can become the dominant contribution to the total logical-qubit requirement as the number of crystallographic nodes increases.

## Connectivity constraint in the Reduced Hamiltonian

In the Reduced Hamiltonian, the connectivity constraint is imposed by specifying the number of intra-cell inter-node edges. For each orbit $O_k$, the corresponding coefficient $C_k$ is defined as

$$C_k = |\{e(i,j,0) \in O_k \mid i \neq j\}|. \quad (14\mathrm{a})$$

Whereas the crossing coefficient $A_{S,k}$ in the Full Hamiltonian indicates whether an orbit crosses a given node partition, $C_k$ counts the individual intra-cell inter-node edges belonging to the orbit. Accordingly, $C_k$ can be greater than one when multiple symmetry-equivalent intra-cell edges belong to the same orbit.

The Reduced Hamiltonian directly penalizes deviations of the total number of selected intra-cell inter-node edges from $N_{\mathrm{node}} - 1$, as expressed in equation (9) of the main text. Since this requirement is imposed as an equality constraint, no auxiliary qubits are required for the connectivity cost term, giving

$$N_{\text{aux}}^{\text{conn,red}} = 0. \quad (14\text{b})$$

The reduction in the logical-qubit requirement is accompanied by a restriction of the accessible connectivity patterns. In particular, a connected periodic network may contain a different number of intra-cell inter-node edges depending on its connectivity and unit-cell representation. Furthermore, the presence of $N_{\text{node}} - 1$ intra-cell inter-node edges alone does not necessarily ensure that all crystallographic nodes belong to the same connected component.

## Total logical-qubit requirements for the hcb topology

The hcb topology provides a representative example of the difference in auxiliary-qubit requirements between the Full and Reduced Hamiltonians. As described in Section I of the main text, the 17 in-window seed edges are classified into six symmetry-distinct edge orbits, resulting in $N_{\text{orbit}} = 6$. All six orbits satisfy the edge-translation rank criterion for $d = 2$, requiring three dimensionality auxiliary qubits.

For the Full Hamiltonian, the two crystallographic nodes, $n_0$ and $n_1$, give a single node partition, $\{n_0\} \mid \{n_1\}$. Among the six edge orbits, $O_0$ to $O_3$ contain inter-node edges crossing this partition, whereas $O_4$ and $O_5$ contain only periodic self-edges (Table S5). Thus, $m_S = 4$ and $B_{\text{conn},S} = 2$, giving the following connectivity cost term

$$H_{\text{connectivity}}^{\text{full,hcb}} = (q_0 + q_1 + q_2 + q_3 - 1 - y_0^{\text{conn}} - 2y_1^{\text{conn}})^2. \quad (15\text{a})$$

Selection of at least one of the four inter-node edge orbits satisfies the connectivity constraint when the auxiliary qubits adopt the corresponding binary representation of the excess number of selected crossing orbits.

For the Reduced Hamiltonian, only $O_0$ contains the zero-translation inter-node edge $e(0,1,(0,0))$, giving $C_0 = 1$ and $C_1 = \cdots = C_5 = 0$. Since $N_{\text{node}} = 2$, the cost reduces to

$$H_{\text{connectivity}}^{\text{red,hcb}} = (q_0 - 1)^2. \quad (15\text{b})$$

The total logical-qubit requirement for each Hamiltonian formulation is obtained by summing the topology-defining qubits and the auxiliary qubits associated with the dimensionality and connectivity constraints.

$$N_{\text{total}}^{m} = N_{\text{orbit}} + N_{\text{aux}}^{\text{dim}} + N_{\text{aux}}^{\text{conn},m}, \qquad m \in \{\text{full}, \text{red}\}. \quad (15\text{c})$$

For the hcb topology, the Full Hamiltonian therefore requires 11 logical qubits, comprising six orbit qubits, three dimensionality auxiliary qubits, and two connectivity auxiliary qubits, consistent with the circuit implementation presented in Figure S4a and Table S7. The corresponding Reduced formulation would require nine logical qubits owing to the elimination of the two connectivity auxiliary qubits.

**Table S6.** The 18 Wyckoff positions of *P6/mmm* (space-group No. 191) in the conventional hexagonal setting. Multiplicity, site symmetry, representative fractional coordinates, and the number of independent positional parameters are listed. The variables $x, y, z$ denote free positional parameters.

| Multiplicity | Wyckoff letter | Site symmetry | Representative fractional coordinates | No. of free parameters |
|---|---|---|---|---|
| 1 | *a* | $6/\mathrm{mmm}$ | $(0, 0, 0)$ | 0 |
| 1 | *b* | $6/\mathrm{mmm}$ | $(0, 0, \frac{1}{2})$ | 0 |
| 2 | *c* | $\overline{6}\mathrm{m}2$ | $(\frac{1}{3}, \frac{2}{3}, 0)$ | 0 |
| 2 | *d* | $\overline{6}\mathrm{m}2$ | $(\frac{1}{3}, \frac{2}{3}, \frac{1}{2})$ | 0 |
| 2 | *e* | $6\mathrm{mm}$ | $(0, 0, z)$ | 1 |
| 3 | *f* | $\mathrm{mmm}$ | $(\frac{1}{2}, 0, 0)$ | 0 |
| 3 | *g* | $\mathrm{mmm}$ | $(\frac{1}{2}, 0, \frac{1}{2})$ | 0 |
| 4 | *h* | $3\mathrm{m}.$ | $(\frac{1}{3}, \frac{2}{3}, z)$ | 1 |
| 6 | *i* | $2\mathrm{mm}$ | $(\frac{1}{2}, 0, z)$ | 1 |
| 6 | *j* | $\mathrm{m}2\mathrm{m}$ | $(x, 0, 0)$ | 1 |
| 6 | *k* | $\mathrm{m}2\mathrm{m}$ | $(x, 0, \frac{1}{2})$ | 1 |
| 6 | *l* | $\mathrm{mm}2$ | $(x, 2x, 0)$ | 1 |
| 6 | *m* | $\mathrm{mm}2$ | $(x, 2x, \frac{1}{2})$ | 1 |
| 12 | *n* | $..\mathrm{m}$ | $(x, 0, z)$ | 2 |
| 12 | *o* | $.\mathrm{m}.$ | $(x, 2x, z)$ | 2 |
| 12 | *p* | $\mathrm{m}..$ | $(x, y, 0)$ | 2 |
| 12 | *q* | $\mathrm{m}..$ | $(x, y, \frac{1}{2})$ | 2 |
| 24 | *r* | 1 | $(x, y, z)$ | 3 |

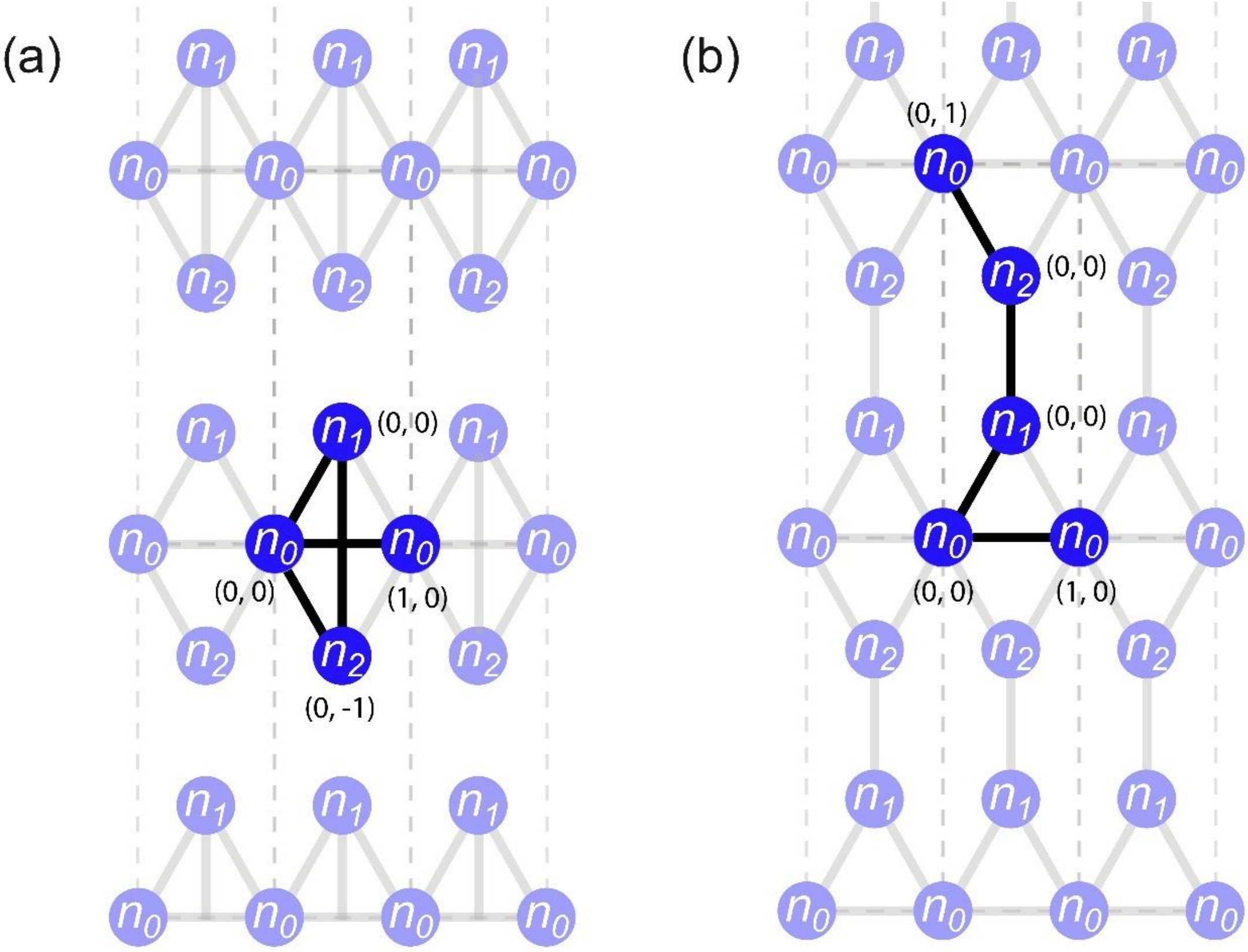

**Figure S3.** Edge-translation rank and periodic dimensionality of two graphs with three nodes per unit cell in space group *Pmmm* (sg No. 47). Both graphs contain the same edge orbit with $R_k = 2$. Black edges highlight representative paths from $n_0(0, 0)$. **(a)** 1D graph. The path through $n_1$ and $n_2$ returns to the starting node. Every reachable copy of $n_0$ lies in the same horizontal row, so the cycle-sum rank is 1 and the candidate fails the 2D criterion. **(b)** 2D sdb net. The path through $n_1$ and $n_2$ reaches $n_0(0, 1)$ in the periodic cell above. Copies of $n_0$ are therefore connected in two independent directions, giving a cycle-sum rank of 2 and satisfying the 2D criterion.

# Note S4. Benchmark calculations and crystallographic reconstruction

For the four benchmarks shown in Figure 4, the QCTD framework was evaluated under different periodic dimensionalities, coordination environments, and crystallographic symmetries. The Full Hamiltonian was used for the two-node hcb and bcu benchmarks, whereas the Reduced Hamiltonian was used for the three-node kgd and sdb benchmarks. Their target configurations and quantum-circuit resources are summarized in Table S7.

All circuit-parameter optimizations were performed using noiseless, finite-shot simulations with the Qiskit Aer sampler. The TwoLocal ansatz consisted of an initial $R_y$ rotation layer, a linear chain of CZ gates, and a second $R_y$ rotation layer, corresponding to one entangling repetition (Figure S4a). The Sampling VQE optimization workflow employing the CVaR objective is illustrated in Figure S4b. For $n$ logical qubits, this circuit contains $2n$ variational parameters. Following the weight calibration calculations described in Note S5, the benchmark calculations were initialized using the circuit parameters from the calculation with the highest zero-cost sampling probability within the selected weight set. Each benchmark calculation used SPSA with blocking enabled and a maximum of 500 iterations. Each circuit evaluation used 32,768 shots, and the CVaR objective with $\alpha = 0.2$ was used throughout.

In the QCTD Hamiltonian formulation, multiple degenerate bitstrings can have zero cost, representing candidate periodic connectivities that satisfy the encoded graph constraints. These bitstrings specify how the nodes are connected, but do not determine their final geometric arrangement or guarantee that the selected edges can be embedded without collisions under the prescribed space group and Wyckoff assignment. Classical post-processing is therefore needed to identify which candidates yield consistent crystallographic .cgd structures. The numbers of sampled zero-cost bitstrings and their reconstruction outcomes are summarized in Table S8.

The hcb benchmark illustrates why this additional assessment is necessary. Selecting $O_0$, $O_2$, or $O_3$ gives zero Hamiltonian cost, yet their geometric embeddings differ. All three candidates have cycle-sum rank 2, meaning that each connected component extends in two independent lattice directions, so 2D structure. The difference can be seen by following paths from node $n_0$ in the reference cell $(0,0)$. With $O_0$ selected, these paths reach the copy of $n_0$ in every cell (Figure S5a). With $O_2$ selected, they reach copies of $n_0$ only in cells whose two indices are both even (Figure S5b). The four $n_0$ sites in a $2 \times 2$ unit-cell therefore belong to four separate nets related by translation. With $O_3$ selected, The reachable copies occur every fourth cell along each lattice direction, giving $4 \times 4 = 16$ separate nets (Figure S5c). In this example, the lattice index counts how many such nets make up the repeated structure. The indices are therefore 1, 4, and 16 for $O_0$, $O_2$, and $O_3$, respectively. Although all three candidates have zero Hamiltonian cost, only $O_0$ has a lattice index of one and proceeds to geometry optimization, yielding the reference hcb structure (Figure S5). Accordingly, the Hamiltonian identifies candidate connectivities, while classical post-processing determines which can be represented consistently within the selected crystallographic setting.

**Table S7.** Target configurations and circuit resources for the four QCTD benchmarks.

| **Parameter** | **hcb** | **bcu** | **kgd** | **sdb** |
| --- | --- | --- | --- | --- |
| Hamiltonian | Full | Full | Reduced | Reduced |
| Periodic dimensionality, $d$ | 2 | 3 | 2 | 2 |
| Nodes per unit cell, $N_{\mathrm{node}}$ | 2 | 2 | 3 | 3 |
| Target coordination numbers | [3, 3] | [8, 8] | [6, 3, 3] | [6, 3, 3] |
| Space group | P6/mmm<br>(No. 191) | $Im\overline{3}m$<br>(No. 229) | P6/mmm<br>(No. 191) | Pmmm<br>(No. 47) |
| Wyckoff combination | 2c | 2a | 1a + 2c | 1a + 2o |
| Total logical qubits | 11 | 12 | 16 | 24 |
| Variational parameters | 22 | 24 | 32 | 48 |

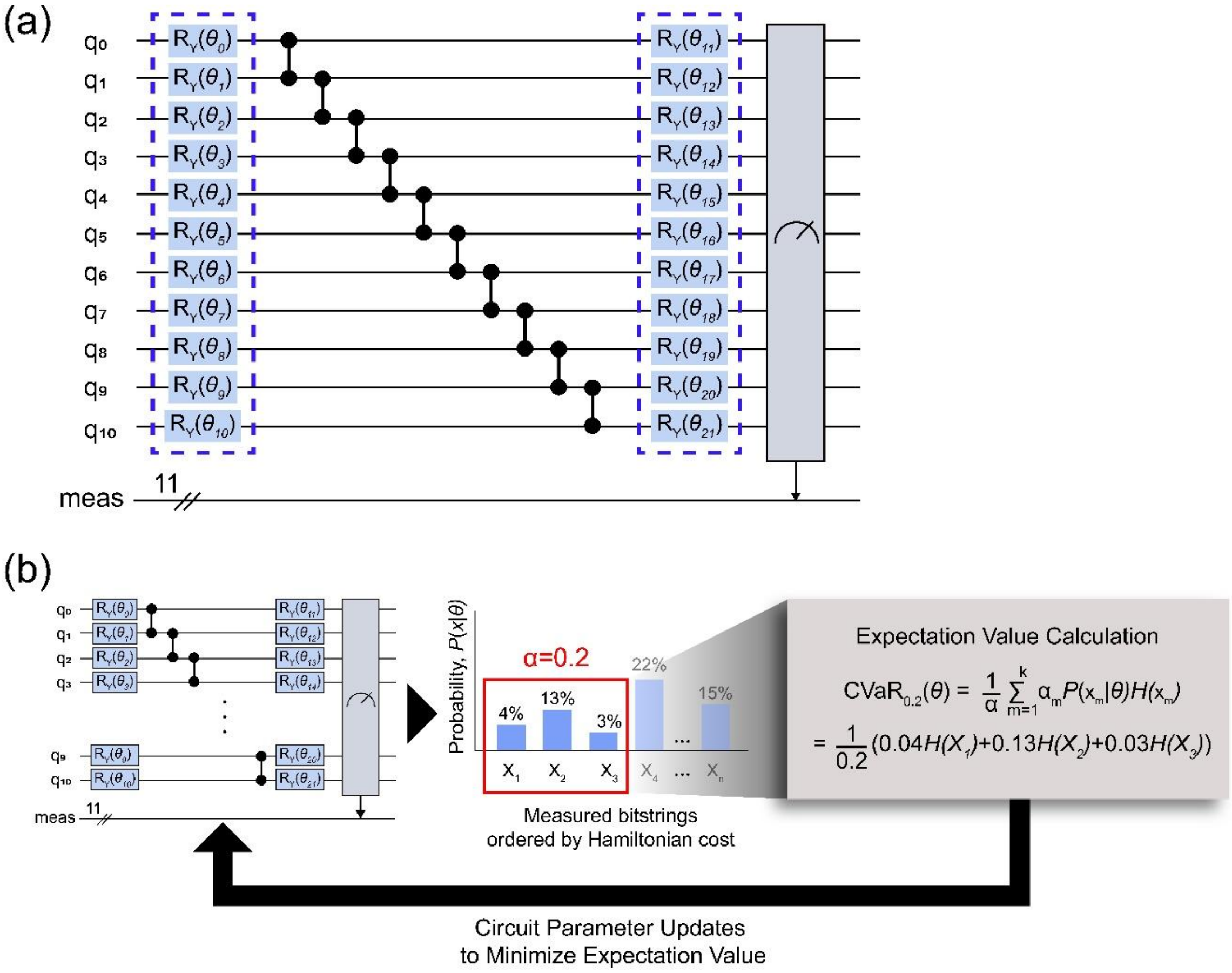

**Figure S4.** Quantum-circuit implementation and Sampling VQE optimization workflow. **(a)** 11-qubit TwoLocal ansatz used to represent the Full Hamiltonian for the hcb topology. The variational parameters $\theta$ associated with the $R_y(\theta)$ rotation gates are highlighted by blue dashed boxes. **(b)** Sampling VQE optimization using the CVaR objective with $\alpha = 0.2$. For each parameter set $\theta$, circuit measurements generate a probability distribution $P(X_m|\theta)$ over measured bitstrings. The measured states are ordered by their Hamiltonian costs, $H(X_m)$, and the lowest-cost 20% of the cumulative probability is used to calculate the CVaR expectation value. The value is supplied to the classical optimizer, which updates $\theta$ and the circuit-evaluation cycle is repeated until convergence.

**Table S8.** Counts of distinct ground-state bitstrings sampled in the final 32,768-shot noiseless evaluation of each QCTD benchmark, grouped by whether classical reconstruction yielded a .cgd file. Each bitstring is counted once regardless of its sampling frequency. Different bitstrings may represent the same net topology.

| Benchmark | Sampled zero-cost bitstrings | Candidates yielding .cgd files | Candidates not retained |
| --- | --- | --- | --- |
| hcb | 3 | 1 | 2 |
| bcu | 2 | 1 | 1 |
| kgd | 1 | 1 | 0 |
| sdb | 2 | 1 | 1 |

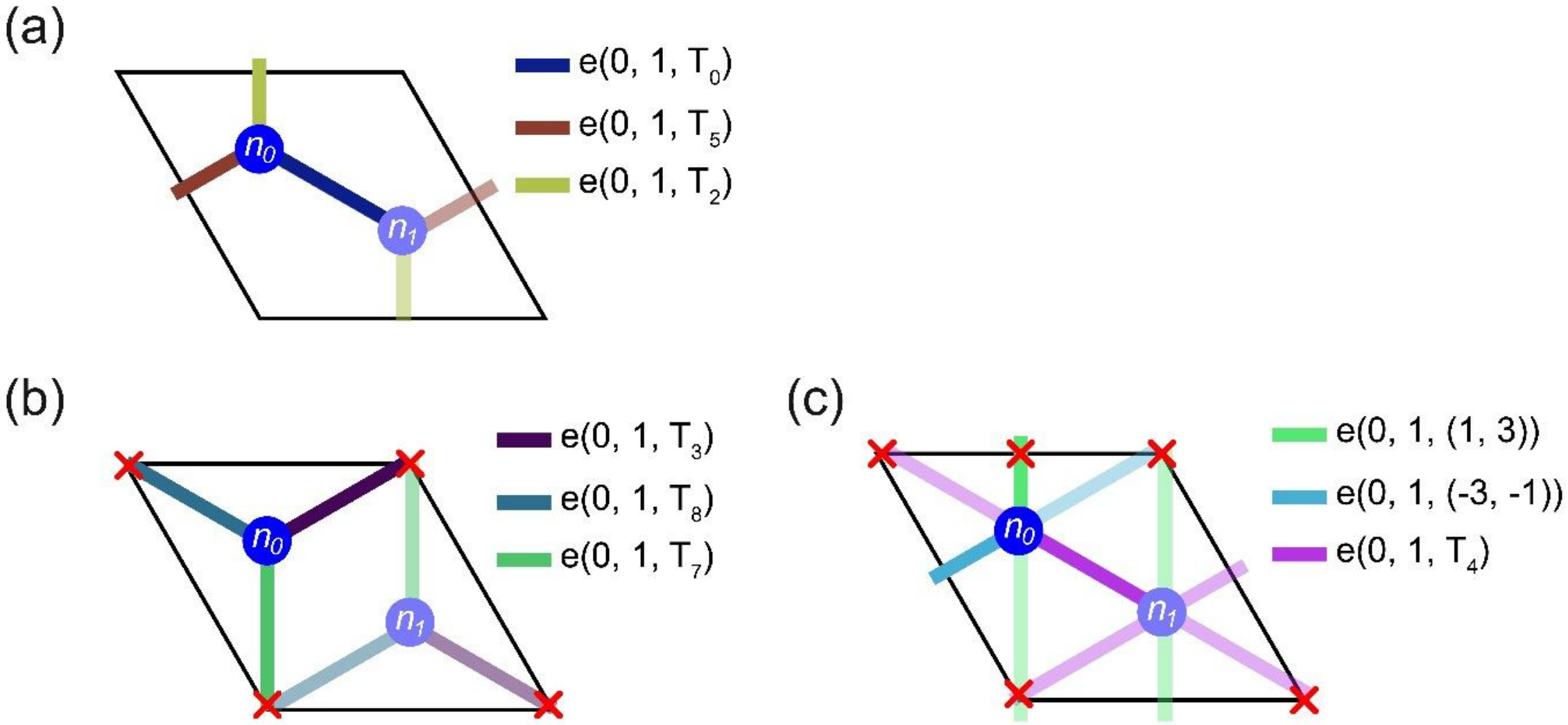

**Figure S5.** Geometric comparison of three zero-cost connectivity candidates from the hcb benchmark, with nodes occupying the 2*c* Wyckoff position of *P6/mmm*. **(a)** $O_0$ produces the regular hcb structure with distinct edge centers. **(b)** $O_2$ and **(c)** $O_3$ produce coincident edge centers at unit-cell vertices, marked by red crosses. Colors distinguish the selected periodic edges, and lighter segments indicate their periodic copies. All three candidates have zero Hamiltonian cost, but only $O_0$ passes the classical reconstruction checks.

(a)

```
CRYSTAL
  NAME hcb_benchmark_cost_0_2c
  GROUP P6/mmm
  CELL 1.73205 1.73205 1.00000 90.0000 90.0000 120.0000
  NODE 1 3 0.33333 0.66667 0.00000
  EDGE 0.33333 0.66667 0.00000 0.66667 0.33333 0.00000
END
```

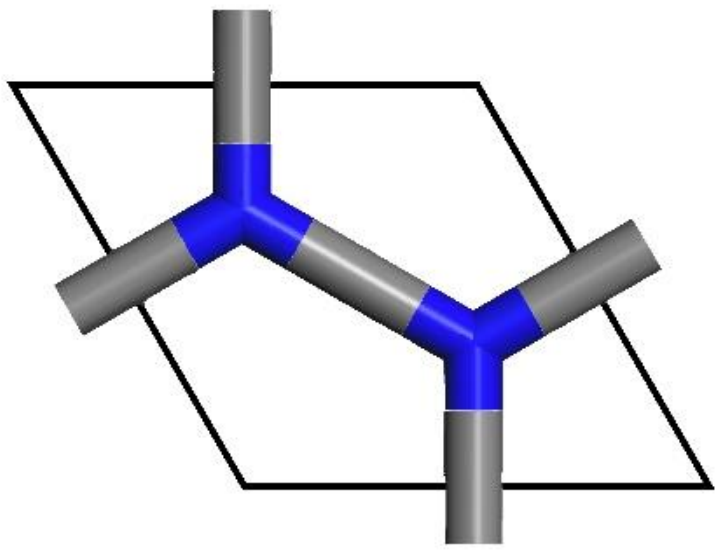

(b)

```
CRYSTAL
  NAME bcu_benchmark_cost_0_2a
  GROUP Im-3m
  CELL 1.15470 1.15470 1.15470 90.0000 90.0000 90.0000
  NODE 1 8 0.00000 0.00000 0.00000
  EDGE 0.00000 0.00000 0.00000 0.50000 0.50000 0.50000
END
```

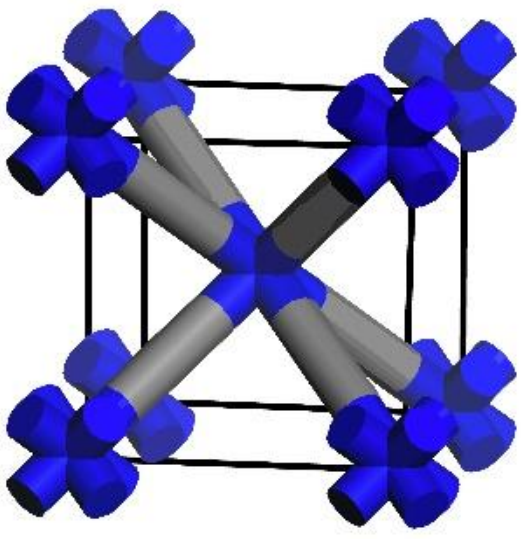

(c)

```
CRYSTAL
  NAME kgd_benchmark_cost_0_1a+2c
  GROUP P6/mmm
  CELL 1.73205 1.73205 1.00000 90.0000 90.0000 120.0000
  NODE 1 6 0.00000 0.00000 0.00000
  NODE 2 3 0.33333 0.66667 0.00000
  EDGE 0.00000 0.00000 0.00000 0.33333 0.66667 0.00000
END
```

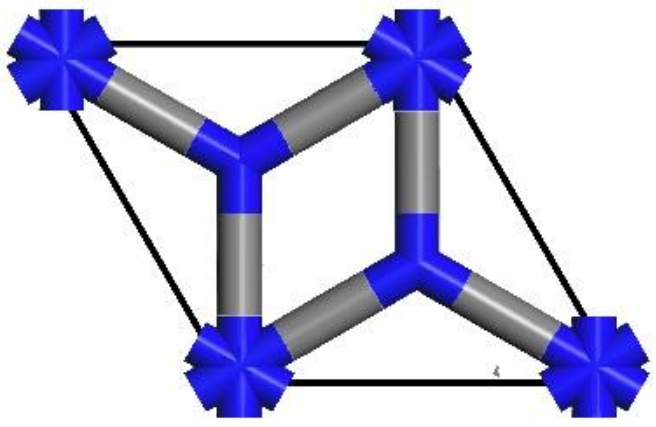

(d)

```
CRYSTAL
  NAME sdb_benchmark_cost_0_1a+2o
  GROUP Pmmm
  CELL 1.00000 2.73205 1.00000 90.0000 90.0000 90.0000
  NODE 1 6 0.00000 0.00000 0.00000
  NODE 2 3 0.50000 0.68301 0.00000
  EDGE 0.00000 0.00000 0.00000 0.50000 -0.31699 0.00000
  EDGE 0.50000 0.68301 0.00000 0.50000 0.31699 0.00000
  EDGE 0.00000 0.00000 0.00000 1.00000 0.00000 0.00000
END
```

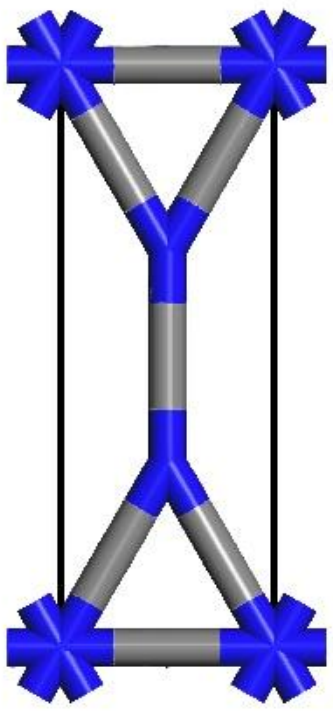

**Figure S6.** Crystal Graph Data (.cgd) files and corresponding crystallographic models reconstructed from selected zero-cost connectivity solutions for the four QCTD benchmarks: **(a)** hcb, **(b)** bcu, **(c)** kgd, and **(d)** sdb. Each panel shows the generated .cgd file content on the left and the corresponding model on the right. Nodes and edges are shown in blue and gray, respectively, with black lines indicating unit-cell boundaries.

## Note S5. Calibration of Hamiltonian penalty weights

The degree, connectivity, and dimensionality penalty weights were calibrated separately for each benchmark using a two-stage procedure. First, each unweighted Hamiltonian component was independently mapped to its diagonal Pauli representation. Its nonconstant coefficient scale was calculated as

$$S_i = \left(\sum_{P \neq I} |c_{i,P}|^2\right)^{\frac{1}{2}} \quad (16)$$

where $c_{i,P}$ is the coefficient of Pauli term $P$ in component $i$. The dimensionality component was used as the reference, giving

$$w_i^{(0)} = \frac{S_{\text{dimension}}}{S_i}, \quad w_{\text{dimension}}^{(0)} = 1 \quad (17)$$

The resulting scales and initial weights are listed in Table S9.

**Table S9.** Nonconstant Pauli-coefficient scales and initial normalized penalty weights.

| Parameter | hcb | bcu | kgd | sdb |
| --- | --- | --- | --- | --- |
| $S_{\text{degree}}$ | 258.034881 | 3026.181753 | 885.985892 | 369.607900 |
| $S_{\text{connectivity}}$ | 3.122499 | 3.122499 | 1.500000 | 1.224745 |
| $S_{\text{dimension}}$ | 10.816654 | 9.539392 | 35.139010 | 35.139010 |
| $w_{\text{degree}}^{(0)}$ | 0.041919347 | 0.003152287 | 0.039660913 | 0.095071046 |
| $w_{\text{connectivity}}^{(0)}$ | 3.464101615 | 3.055050463 | 23.426006441 | 28.690881246 |

In the second stage, the degree and connectivity weights were independently multiplied by factors $f_{\text{degree}}, f_{\text{connectivity}} \in \{0.5, 1, 2\}$, producing nine candidate weight sets per topology. The dimensionality and auxiliary weights were fixed at 1. Three calibration runs were performed for each weight set, giving 27 runs per benchmark and 108 runs in total. The Hamiltonian weights remained fixed within each calculation, while the circuit parameters were optimized.

Each calibration run started with all rotation angles set to zero and comprised 150 SPSA iterations with blocking enabled, 8,192 shots per circuit evaluation, and a CVaR objective with $\alpha = 0.2$. For calculation index $s = 0, 1, 2$, the optimizer and training-sampler seeds were $2700 + s$ and $3700 + s$, respectively. Each optimized circuit was then evaluated independently using 32,768 shots with sampler seed $103700 + s$. The same three sets of seeds were used for all nine candidate weight sets.

Candidate weights were ranked primarily by their mean zero-cost sampling probability,

$$\overline{P_0} = \frac{1}{3} \sum_{s=0}^{2} P_{0,s} \quad (18)$$

where $P_{0,s}$ is the fraction of evaluation shots assigned a zero Hamiltonian cost in calculation $s$. Ties were resolved using the mean sampled CVaR, followed by the mean best sampled cost and the mean reported Sampling VQE objective. The selected weights and calibration performance are summarized in Table S10 and Figure S7.

**Table S10.** Selected penalty weights and zero-cost sampling probabilities from the weight calibration calculations. The dimensionality and auxiliary weights were fixed at 1. For each selected weight set, the last row reports the mean and standard deviation of the zero-cost probabilities across the three calibration runs.

| **Parameter** | **hcb** | **bcu** | **kgd** | **sdb** |
| --- | --- | --- | --- | --- |
| $f_{\mathrm{degree}}$ | 1.0 | 0.5 | 2.0 | 2.0 |
| $f_{\mathrm{connectivity}}$ | 0.5 | 2.0 | 1.0 | 0.5 |
| $w_{\mathrm{degree}}$ | 0.041919347 | 0.001576143 | 0.079321827 | 0.190142092 |
| $w_{\mathrm{connectivity}}$ | 1.732050808 | 6.110100927 | 23.426006441 | 14.345440623 |
| $\overline{P_0}$, mean ± SD (%) | 40.32 ± 10.11 | 27.56 ± 3.70 | 24.84 ± 14.83 | 2.54 ± 3.44 |

The dimensionality and auxiliary weights were 1 for all selected candidates. Standard deviations describe variation across the three weight calibration calculations with different seeds.

Within each selected weight set, the optimized circuit parameters from the calculation with the highest zero-cost sampling probability were used to initialize the benchmark calculation (Figure S7, Note S4). All calibration probabilities refer to the combined zero-cost bitstrings before crystallographic reconstruction and geometric validation.

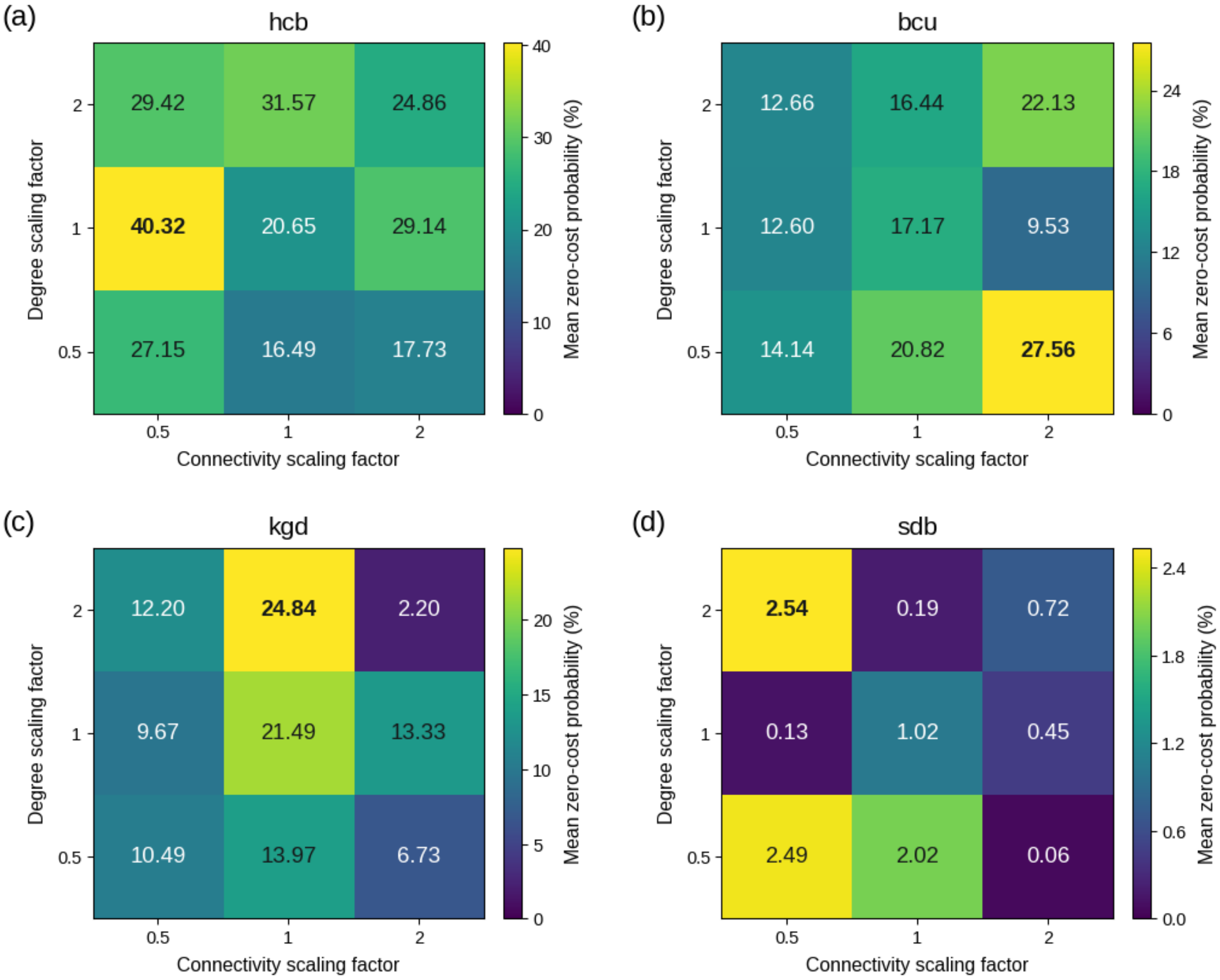

**Figure S7.** Calibration of Hamiltonian penalty weights for the four QCTD benchmarks. Mean zero-cost sampling probabilities for the nine degree-connectivity weight combinations evaluated for **(a)** hcb, **(b)** bcu, **(c)** kgd, and **(d)** sdb. Each candidate weight set was evaluated using three independently initialized weight calibration calculations with 150 SPSA iterations each.

# Note S6. VQE performance comparison on a classical simulator and quantum hardware

The hardware calculations presented in Figure 4 evaluate circuits whose parameters were previously optimized using classical simulations. To examine whether QCTD circuit parameters can also be optimized using measurement feedback from a quantum processor, an additional VQE calculation was performed for the hcb benchmark. The Full Hamiltonian was constructed for two three-coordinated nodes occupying the $2c$ Wyckoff position of *P6/mmm*, giving 11 logical qubits comprising six orbit qubits and five auxiliary qubits. The TwoLocal ansatz contained two layers of $R_y$ rotations separated by a linear chain of CZ gates, with 22 variational parameters. The degree, connectivity, dimensionality, and auxiliary penalty weights were fixed at 0.041919347, 1.732050808, 1, and 1, respectively, using the previously selected hcb weight set (Table S10).

Fifty simulator runs were performed using Qiskit Aer without a device-noise model. To examine the convergence of the VQE optimization from a common, unoptimized starting point, all runs started from the same randomly generated parameter vector, with rotation angles drawn uniformly from $[-\pi, \pi]$. The simulator ensemble therefore describes stochastic variation at a fixed initial point rather than variation across different initial parameter assignments. Each run consisted of 50 first-order SPSA updates using a CVaR objective with $\alpha = 0.2$, calculated from the lowest-cost 20% of the measured probability distribution. Optimization measurements used 4,096 shots per parameter set. The learning-rate and perturbation schedules were calibrated once on the simulator and shared across all calculations: $a_t = 0.065394t^{-0.602}, \quad c_t = 0.2t^{-0.101}, \quad t = 1, \ldots, 50.$

A single hardware optimization trajectory was then performed on IBM’s superconducting quantum processor, ibm_fez, using the same ansatz, initial parameters, Hamiltonian weights, shot count, and SPSA schedules. Its perturbation sequence was matched to one simulator run. At each update, the circuit was measured at two perturbed parameter sets, and the resulting QPU-derived CVaR values were used to estimate the gradient and update the parameters through the classical SPSA optimizer. The circuit was additionally evaluated at each updated parameter set to monitor the progress of the optimization. Thus, the hardware calculation started from an unoptimized parameter vector and used QPU measurements throughout the parameter optimization. The parameterized circuit was transpiled once using optimization level 3 and retained throughout the calculation. Dynamical decoupling, gate twirling, and measurement twirling were disabled.

Figure S8 shows the mean Hamiltonian cost over the complete measured distribution. The hardware optimization closely followed the overall convergence trend observed in the simulator calculations. The simulator mean Hamiltonian cost decreased from 35.43 to 10.27 over 50 SPSA updates, while the hardware mean cost decreased similarly from 35.54 to 10.07, corresponding to reductions of 71.0% and 71.7%, respectively. The hardware CVaR objective also decreased from 16.12 to 1.70, compared with a decrease from 16.25 to 1.28 for the simulator ensemble mean. These results support the feasibility of optimizing QCTD circuits using QPU measurement feedback within the 50-update calculation.

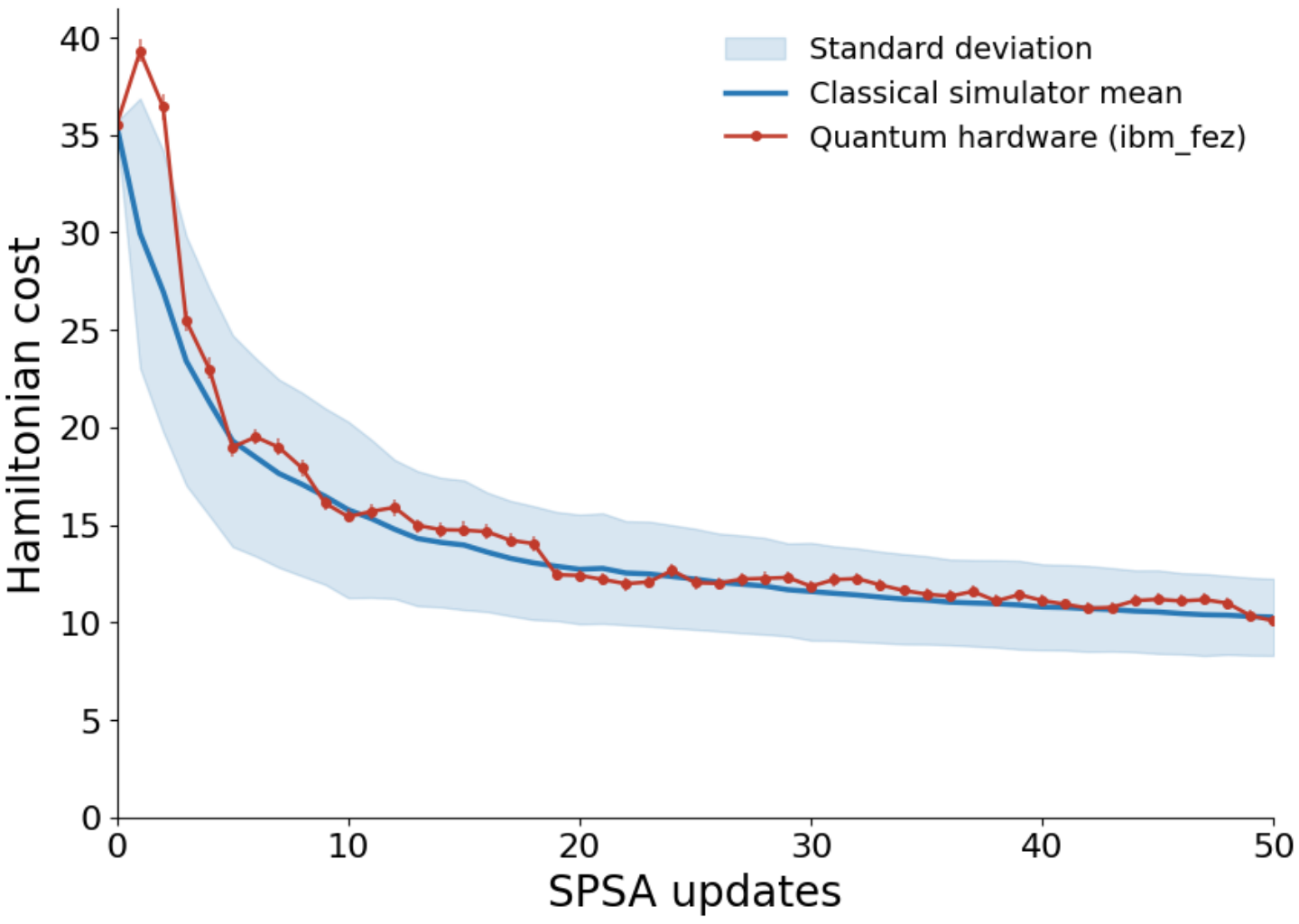

**Figure S8.** Comparison of simulator and quantum hardware-based VQE optimization for the hcb topology. Mean Hamiltonian cost as a function of SPSA updates. The blue line and shaded region represent the mean and ±1 standard deviation across 50 classical simulator runs, respectively. Red circles show a single VQE optimization trajectory on the IBM Quantum processor ibm_fez, with error bars indicating 95% bootstrap confidence intervals obtained from 200 resamplings of the measurement counts at each point. These intervals describe finite-shot uncertainty within the hardware trajectory. Both calculations use the CVaR objective with $\alpha = 0.2$ for optimization.

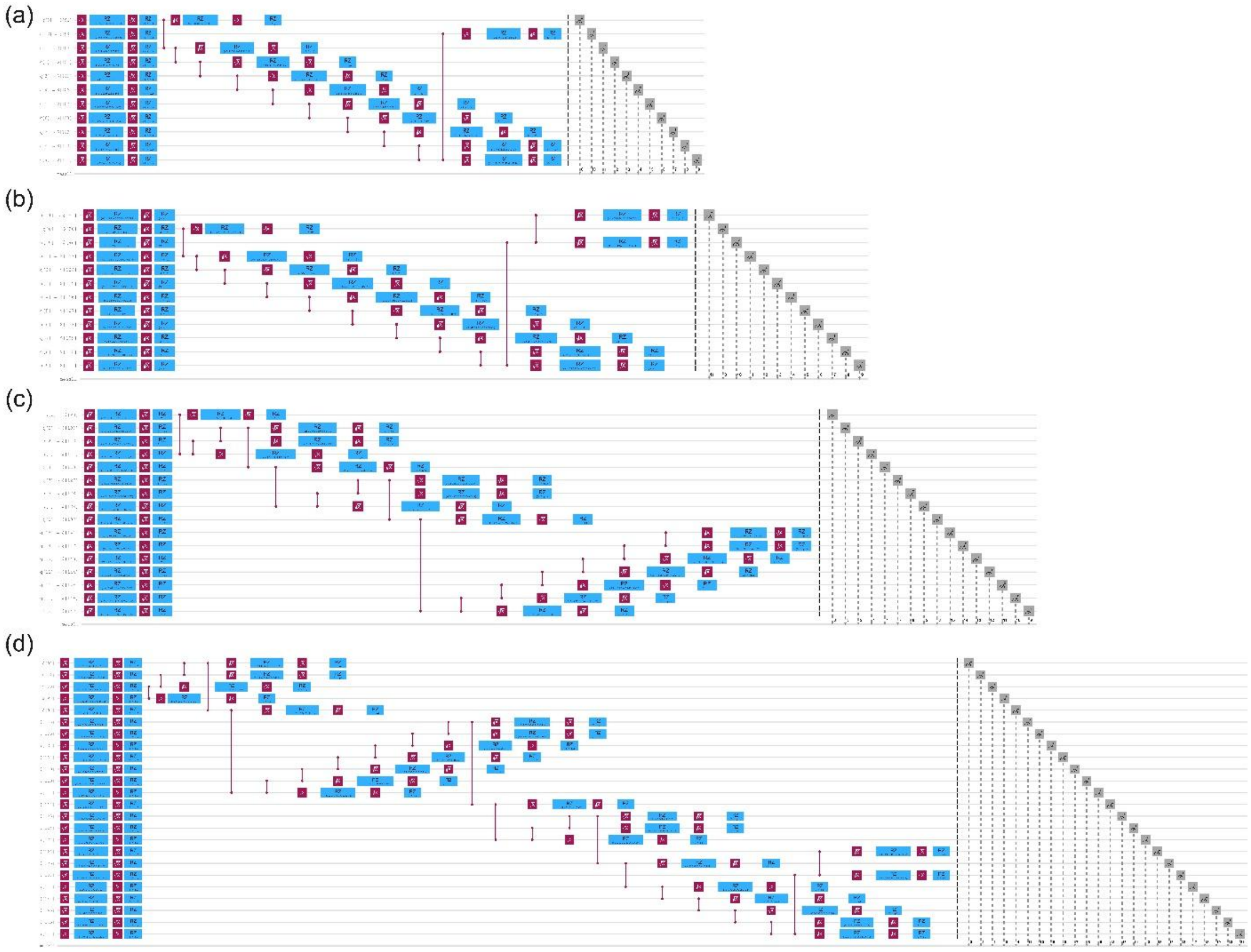

**Figure S9.** Transpiled TwoLocal circuits for **(a)** hcb, **(b)** bcu, **(c)** kgd, and **(d)** sdb executed on IBM’s superconducting quantum processor, ibm_fez. The circuits were bound to the optimized parameters obtained from noiseless Sampling VQE calculations and transpiled to the native hardware gate set using optimization level 3. Each circuit was measured using 32,768 shots without additional parameter optimization on the quantum processor.

**Table S11.** Distribution of three-dimensional binodal topologies in the RCSR database according to node coordination numbers and crystal symmetry. The analysis includes 380 binodal nets with two distinct coordination numbers ranging from 3 to 8. Low-symmetry crystal systems comprise triclinic, monoclinic, and orthorhombic systems (space groups 1-74), whereas higher-symmetry crystal systems comprise tetragonal, trigonal, hexagonal, and cubic systems (space groups 75-230). The coordination-number combinations (6, 7) and (7, 8) occur exclusively in the higher-symmetry subset of the database and were selected as design targets for QCTD.

| Coordination combination | Low symmetry (SG 1-74) | High symmetry (SG 75-230) |
| --- | --- | --- |
| (3,4) | 25 | 78 |
| (3,5) | 7 | 22 |
| (3,6) | 10 | 49 |
| (3,7) | 1 | 6 |
| (3,8) | 1 | 10 |
| (4,5) | 6 | 27 |
| (4,6) | 9 | 49 |
| (4,7) | 0 | 0 |
| (4,8) | 1 | 28 |
| (5,6) | 6 | 12 |
| (5,7) | 2 | 2 |
| (5,8) | 1 | 2 |
| (6,7) | 0 | 5 |
| (6,8) | 4 | 15 |
| (7,8) | 0 | 2 |
| Total | 73 | 307 |

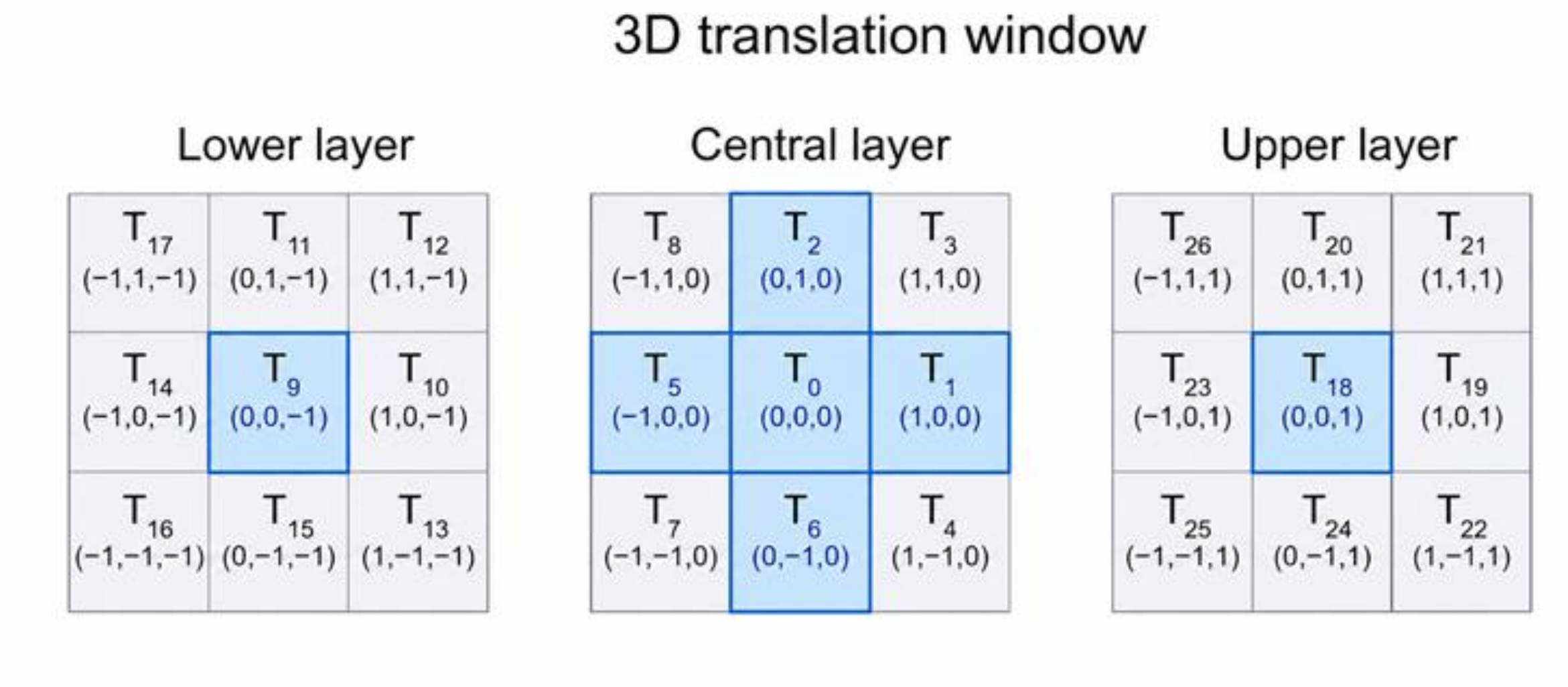

**Figure S10.** Seven-vector translation window used for the rational design of three-dimensional crystalline topologies. The 27 translation vectors of the default three-dimensional translation window are arranged in three layers corresponding to $z = -1, 0,$ and $1$. The seven vectors highlighted in blue comprise the reference cell, $(0, 0, 0)$, and its six axial neighbors, $(\pm 1, 0, 0), (0, \pm 1, 0)$ and $(0, 0, \pm 1)$. These vectors are used for initial periodic-edge enumeration to reduce the number of candidate edge orbits while retaining translations along all three lattice directions. Symmetry-generated edges outside this window are retained during orbit construction.

## Note S7. Identification of equivalent Hamiltonian settings

Different Wyckoff combinations can yield equivalent Hamiltonians when they differ only in the choice of crystallographic axes, origin, or node labeling. For each space group and coordination assignment, equivalence was assessed by allowing permutations and reversals of the crystallographic axes, a common shift of the origin, and interchange of symmetry-equivalent nodes. Two settings were considered equivalent if their node coordinates and complete sets of candidate edge orbits, including the associated lattice-translation vectors, coincided under these transformations. Only one representative of each equivalent set was retained.

For example, the (1a+2l), (1a+2p), and (1a+2t) Wyckoff combinations in *Pmmm* differ only in the direction along which the fractional coordinate of node B can vary as described below. Interchanging the crystallographic axes maps these three configurations onto one another, yielding identical Hamiltonians up to a relabeling of the qubits. Accordingly, only the (1a+2l) combination was retained as a representative.

| Wyckoff combination | Node A | Node B | Total qubits |
| --- | --- | --- | --- |
| 1a + 2l | (0, 0, 0) | (x, 0.5, 0.5) | 33 |
| 1a + 2p | (0, 0, 0) | (0.5, y, 0.5) | 33 |
| 1a + 2t | (0, 0, 0) | (0.5, 0.5, z) | 33 |

**Table S12.** Candidate Wyckoff combinations and corresponding qubit requirements for the rational design of low-symmetry binodal topologies. Eight and four distinct design conditions were identified for the [8, 7, 7] and [6, 7, 7] coordination assignments, respectively, after applying the local coordination geometry and coordination number constraints and removing equivalent Hamiltonian settings. The total qubit requirements were calculated using the Full Hamiltonian with the seven-vector translation window shown in Figure S10. For each coordination assignment, the three configurations requiring the fewest qubits are highlighted in bold and were selected for Sampling VQE calculations (Table 1).

| Node coordination numbers | Space group | Wyckoff positions | Total number of qubits |
| --- | --- | --- | --- |
| **[8, 7, 7]** | ***Pmmm* (No.47)** | **1b + 2l** | **28** |
| **[8, 7, 7]** | ***Pmmm* (No. 47)** | **1a + 2j** | **31** |
| **[8, 7, 7]** | ***Pmmm* (No. 47)** | **1a + 2l** | **33** |
| [8, 7, 7] | *P222* (No. 16) | 1a + 2j | 35 |
| [8, 7, 7] | *P222* (No. 16) | 1b + 2l | 35 |
| [8, 7, 7] | *P222* (No. 16) | 1a + 2l | 37 |
| [8, 7, 7] | *Pmmm* (No. 47) | 1b + 2j | 43 |
| [8, 7, 7] | *P222* (No. 16) | 1b + 2j | 51 |
| **[6, 7, 7]** | ***P222* (No. 16)** | **1a + 2j** | **35** |
| **[6, 7, 7]** | ***P222* (No. 16)** | **1b + 2l** | **35** |
| **[6, 7, 7]** | ***P222* (No. 16)** | **1a + 2l** | **37** |
| [6, 7, 7] | *P222* (No. 16) | 1b + 2j | 51 |

## Note S8. Sampling VQE calculations for crystalline topology discovery

The Hamiltonian penalty weights for the six design conditions in Table 1 were calibrated following the normalization and scaling procedures described in Note S5. For topology discovery, the weight set yielding the largest number of distinct zero-cost bitstrings across the three calibration runs was selected. Repeated observations of the same bitstring within or across calibration runs were counted only once. Ties were resolved by the higher zero-cost probability, followed by the lower mean sampled CVaR. The selected penalty weights and calibration results are summarized in Table S13.

For each design condition, a single production calculation was performed using the selected penalty weights with all rotation angles reinitialized to zero. This is because, for Hamiltonians with multiple degenerate ground states, the initial circuit parameters can influence which subset of ground states is preferentially sampled during VQE optimization[2]. Consequently, transferring the optimized circuit parameters from a single calibration run may favor the connectivity solutions already sampled during that run. To avoid introducing such a preference, each production calculation was independently initiated from the all-zero state.

Each production calculation consisted of 200 SPSA iterations with 8,192 shots per circuit evaluation and a CVaR objective with $\alpha = 0.2$. At each iteration, zero-cost bitstrings were collected from the two perturbed circuits used for gradient estimation and the circuit evaluated at the proposed parameter update. The cumulative number of distinct zero-cost bitstrings obtained during optimization is presented in Figure 5a. The final optimized circuits were independently evaluated using 32,768 shots (Figures 5b and 5c). Zero-cost bitstrings obtained during optimization and final noiseless evaluation were combined, and duplicate bitstrings were removed within each design condition before classical post-processing (Table S14).

**Table S13.** Selected Hamiltonian penalty weights and Sampling VQE calibration results for the six crystallographic design conditions. $N_{zero}$ denotes the total number of zero-cost observations across three independent final measurements of 32,768 shots each. $N_{distinct}$ denotes the number of distinct zero-cost bitstrings obtained from their union. The dimensionality weight was fixed at $w_{\text{dimension}} = 1$.

| **Design condition** | $f_{\text{degree}}$ | $f_{\text{connectivity}}$ | $w_{\text{degree}}$ | $w_{\text{connectivity}}$ | $N_{zero}$ | $N_{distinct}$ |
| --- | --- | --- | --- | --- | --- | --- |
| A1 | 1.0 | 0.5 | 0.00255846 | 0.00961035 | 154 | 10 |
| A2 | 0.5 | 1.0 | 0.00153559 | 0.02515906 | 33 | 12 |
| A3 | 2.0 | 0.5 | 0.01736374 | 0.09027510 | 59 | 19 |
| B1 | 2.0 | 0.5 | 0.01717280 | 0.02596319 | 2,361 | 34 |
| B2 | 1.0 | 0.5 | 0.00858640 | 0.02596319 | 133 | 19 |
| B3 | 2.0 | 1.0 | 0.22970699 | 0.69457840 | 25 | 19 |

**Table S14.** Classical post-processing outcomes of the distinct zero-cost bitstrings collected for the six crystallographic design conditions. Candidates were counted separately for each design condition. The single-net column denotes the number of candidates satisfying both the periodic dimensionality and lattice-index requirements. Geometric rejection categories are mutually exclusive. Topologically equivalent .cgd structures were identified using Systre keys. Other geometric failures include insufficient separation between edge centers or between edge centers and nodes, incorrect nearest-node assignments, or a combination of these conditions.

| Design condition | Distinct zero-cost bitstrings | Rank $< 3$ | Lattice index $> 1$ | Single nets | Unavoidable midpoint collisions | Other geometric failures | Valid CGDs | Distinct topologies |
|---|---|---|---|---|---|---|---|---|
| A1 | 31 | 0 | 12 | 19 | 10 | 9 | 0 | 0 |
| A2 | 29 | 4 | 21 | 4 | 4 | 0 | 0 | 0 |
| A3 | 105 | 11 | 50 | 44 | 32 | 10 | 2 | 1 |
| B1 | 151 | 1 | 43 | 107 | 97 | 10 | 0 | 0 |
| B2 | 178 | 0 | 29 | 149 | 148 | 1 | 0 | 0 |
| B3 | 308 | 0 | 40 | 268 | 252 | 15 | 1 | 1 |
| Total | 802 | 16 | 195 | 591 | 543 | 45 | 3 | 2 |

(a)

```
CRYSTAL
  NAME qctd-1
  GROUP Pmmm
  CELL 2.38258 1.00000 1.04330 90.0000 90.0000 90.0000
  NODE 1 8 0.00000 0.00000 0.00000
  NODE 2 7 0.70986 0.50000 0.50000
  EDGE 0.00000 0.00000 0.00000 -0.29014 0.50000 0.50000
  EDGE 0.70986 0.50000 0.50000 0.29014 0.50000 0.50000
  EDGE 0.70986 0.50000 0.50000 0.70986 1.50000 0.50000
END
```

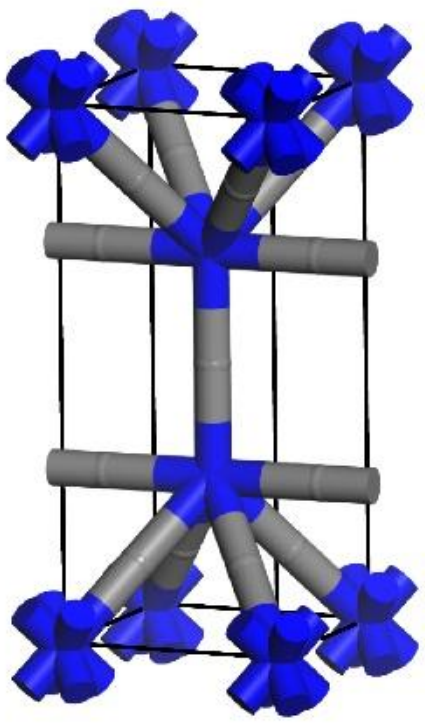

(b)

```
CRYSTAL
  NAME qctd-2
  GROUP P222
  CELL 2.41421 1.00000 1.00000 90.0000 90.0000 90.0000
  NODE 1 6 0.00000 0.00000 0.00000
  NODE 2 7 0.29289 0.50000 0.50000
  EDGE 0.00000 0.00000 0.00000 0.29289 0.50000 -0.50000
  EDGE 0.29289 0.50000 0.50000 0.70711 0.50000 0.50000
  EDGE 0.00000 0.00000 0.00000 0.00000 1.00000 0.00000
  EDGE 0.29289 0.50000 0.50000 0.29289 0.50000 1.50000
  EDGE 0.29289 0.50000 0.50000 0.29289 1.50000 0.50000
END
```

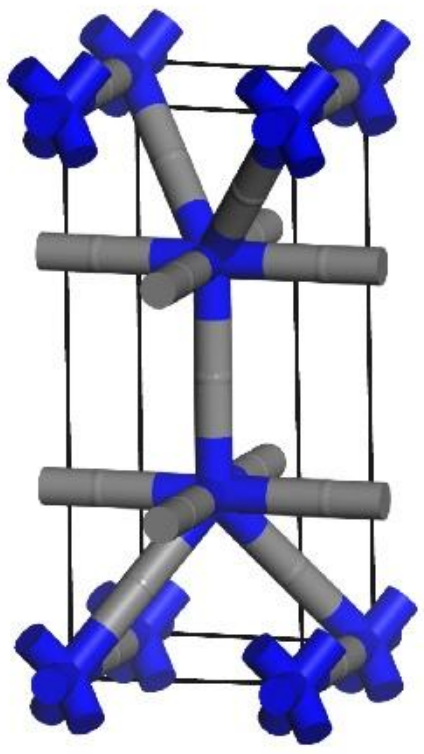

**Figure S11.** Crystal Graph Data (.cgd) files and corresponding three-dimensional structures of the two candidate topologies generated by QCTD. **(a)** qctd-1 obtained under design condition A3 in space group *Pmmm* (No. 47), with node coordination numbers of [8, 7, 7]. **(b)** qctd-2 obtained under design condition B3 in space group *P222* (No. 16), with node coordination numbers of [6, 7, 7]. Nodes and edges are shown in blue and gray, respectively, with black lines indicating unit-cell boundaries.

**Table S15.** Geometric comparison of the local coordination environments of qctd-1 and qctd-2 with node building blocks in the PORMAKE[3] database derived from experimentally reported structures in the CoRE MOF database. X and Y denote the crystallographically distinct node types occupying Wyckoff positions with multiplicities of one and two, respectively. The root-mean-square deviation (RMSD) was calculated between the normalized connection-direction vectors of each node and those of the corresponding building block. Building blocks with an RMSD below 0.3 were considered locally compatible. The minimum RMSD corresponds to the best-matching building block for each crystallographically distinct node in the reconstructed structures shown in Figure S11.

| Topology | Node | Coordination number | Available building blocks | Building blocks with RMSD $< 0.3$ | Best-matching building block | Minimum RMSD | CSD refcode |
| --- | --- | --- | --- | --- | --- | --- | --- |
| qctd-1 | X | 8 | 114 | 92 | N293 | 0.020 | YUVGOL |
| qctd-1 | Y | 7 | 5 | 2 | N233 | 0.169 | IYUHIU |
| qctd-2 | X | 6 | 204 | 8 | N308 | 0.226 | GAJTOC |
| qctd-2 | Y | 7 | 5 | 3 | N599 | 0.209 | ODODUI |

# Reference

(1) Müller, U.; Wondratschek, H. International Tables for Crystallography, Volume A1. *Acta Crystallogr A* **2005**, *61*, C132-C132.

(2) Clemente, G.; Crippa, A.; Jansen, K.; Ramírez-Uribe, S.; Rentería-Olivo, A. E.; Rodrigo, G.; Sborlini, G. F. R.; Silva, L. V. Variational quantum eigensolver for causal loop Feynman diagrams and directed acyclic graphs. *Phys Rev D* **2023**, *108* (9). DOI: ARTN 096035 10.1103/PhysRevD.108.096035.

(3) Lee, S.; Kim, B.; Cho, H.; Lee, H.; Lee, S. Y.; Cho, E. S.; Kim, J. Computational Screening of Trillions of Metal-Organic Frameworks for High-Performance Methane Storage. *ACS Appl Mater Interfaces* **2021**, *13* (20), 23647-23654. DOI: 10.1021/acsami.1c02471.